\documentclass[aps,pra,twocolumn,amsmath,amssymb,nofootinbib,floatfix]{revtex4-2}
\usepackage{graphicx}
\usepackage[dvipsnames]{xcolor}
\usepackage{placeins}
\usepackage{hyperref}
\usepackage{amsthm}
\usepackage{soul}
\theoremstyle{definition}
\newtheorem{assumption}{Assumption}
\newtheorem{Condition}{Condition}

\providecommand{\ket}[1]{\lvert #1\rangle}
\providecommand{\bra}[1]{\langle #1\rvert}
\providecommand{\Symp}{\mathrm{Symp}}
\definecolor{ink2}{HTML}{52514E}
\definecolor{fill2l}{HTML}{CFE0F6}
\definecolor{fillfixed}{HTML}{C6ECDD}
\definecolor{fillgrow}{HTML}{D6D1EE}
\definecolor{filldec}{HTML}{F2E4B3}
\definecolor{fillcx}{HTML}{FAD8C8}
\definecolor{fillnone}{HTML}{E4E4E1}
\newcommand{\cell}[4]{\setlength{\fboxsep}{0pt}\colorbox{#1}{\parbox[c][#2][c]{#3}{\centering #4}}}
\newcommand{\task}[2]{\parbox[c][#1][c]{0.245\textwidth}{\raggedright #2}}
\newcommand{\sub}[1]{{\scriptsize\color{ink2}#1}}

\begin{document}

\title{The Computational Reach of Classical Analogues of Hamiltonian Decoded Quantum Interferometry}

\author{Nadav Carmel}
\author{Netanel H. Lindner}
\affiliation{Department of Physics, Technion -- Israel Institute of Technology, Haifa 3200003, Israel}

\begin{abstract}
Hamiltonian decoded quantum interferometry (HDQI) prepares a purification of the state $\rho_{\mathcal{P}_{\ell}}(H)=\mathcal{P}_{\ell}(H)^{\dagger}\mathcal{P}_{\ell}(H)/\mathrm{Tr}\left(\mathcal{P}_{\ell}(H)^{\dagger}\mathcal{P}_{\ell}(H)\right)$ for a Hamiltonian $H$ and a polynomial $\mathcal{P}_{\ell}$ of degree $\ell$, given a condition on the structure of $H$ and quantum access to a state that contains information on both the Hamiltonian and the polynomial, called HDQI's \textit{pilot} state. It is important to identify physical quantities and Hamiltonians for which HDQI offers an advantage over classical computational methods.  We  examine the reach of classical algorithms working under conditions analogous to those of HDQI. To this end, we find conditions under which expectation values in the output state of HDQI reduce to inner products which can be evaluated efficiently classically, involving classical approximate representations of the pilot state. We use this to perform physically motivated tasks, such as computation of expectation values, time dependent correlation functions and bit string sampling from states of the form $\rho_{\mathcal{P}_{\ell}}(H)$. We also find new types of Hamiltonians, defined by a condition on their anticommutation graph, for which the pilot state corresponding to $\mathcal P_\ell$ is a matrix product state with bond dimension $\ell+1$. We show that these Hamiltonians define a class which generalizes the two known classes of Hamiltonians amenable to HDQI. These results allow us to narrow down the conditions under which  HDQI may have a quantum advantage.
\end{abstract}

\maketitle

\section{Introduction}
\label{sec:intro}

Understanding equilibrium and dynamical properties of strongly correlated quantum systems is a fundamental challenge in modern physics and chemistry. 
Simulating such a system often requires computing either the ground state, the Gibbs state, or its time-evolution operator~\cite{landau1980statistical,altland2010condensed,sachdev2011quantum}, which are functions of the Hamiltonian $H$. 
On a quantum computer, ground states can be prepared by a variety of methods including: variational optimization of parametrized circuits~\cite{peruzzo2014variational,cerezo2021variational}, phase estimation~\cite{kitaev1995quantum,abrams1999quantum,aspuru2005simulated}, projecting a trial state with a spectral filter~\cite{poulin2009preparing,lin2020near}, quantum Krylov methods~\cite{stair2020multireference,cortes2022quantum,kirby2023exact,seki2021quantum,rammal2026orthogonal}, imaginary-time evolution~\cite{motta2020determining}, and dissipative dynamics~\cite{kraus2008preparation,verstraete2009quantum,cubitt2023dissipative}; Gibbs states can be prepared by sampling based on phase estimation~\cite{poulin2009sampling}, by quantum Metropolis sampling~\cite{temme2011quantum}, and by simulating Lindblad dynamics whose steady state is the Gibbs state~\cite{chen2023quantum,chen2023efficient};  Hamiltonian simulation methods are used for time-evolving quantum states~\cite{childs2012hamiltonian,low2017optimal}. A primitive common to many of these methods is the application of a polynomial in $H$. The projector, $e^{-\beta H}$, and $e^{-iHt}$ can each be approximated by a polynomial, and its degree sets the computational complexity of a corresponding quantum algorithm~\cite{low2017optimal,low2019hamiltonian,gilyen2019quantum,martyn2021grand}.

Recently, Hamiltonian decoded quantum interferometry (HDQI)~\cite{schmidhuber2025hamiltonian,bu2026hamiltonian} was proposed as a quantum algorithm to apply polynomials of the Hamiltonian. 
Given a Hamiltonian $H$ on $n$ qubits and a polynomial $\mathcal{P}_{\ell}(H)$ of degree $\ell$, HDQI prepares the state
\begin{equation}
  \rho_{\mathcal{P}_{\ell}}=\frac{\mathcal{P}_{\ell}(H)^{\dagger}\mathcal{P}_{\ell}(H)}{\mathrm{Tr}\,\mathcal{P}_{\ell}(H)^{\dagger}\mathcal{P}_{\ell}(H)}, \label{eq:hdqi-rho}
\end{equation}
by preparing its purification
$\ket{\Psi}\propto\bigl(\mathcal{P}_{\ell}(H)\otimes I\bigr)\ket{\Phi^{n}}$, where
$\ket{\Phi^{n}} \propto \sum_{\vec x\in\{0,1\}^{n}}\ket{\vec x}\ket{\vec x}$ is the
maximally entangled state of two $n$-qubit \textit{state} registers (Sec.~\ref{sec:hdqi}). Our results build on the structure of HDQI, so we first give a high-level overview of the quantum algorithm, which proceeds in three steps: (i) prepare a state that contains information on the polynomial and the Hamiltonian into a \textit{pilot} register, (ii) apply products of Hamiltonian terms (products of Pauli strings) to the first state register controlled on the pilot state, and (iii) disentangle the pilot register from the state registers.

We now describe each step in more detail. First, a quantum circuit prepares an auxiliary \textit{pilot} register in the \textit{pilot state} $\sum_{\vec y}w_{\vec y}\ket{\vec y}$, a superposition of labels $\vec y\in\{0,1\}^{m}$ with at most $\ell$ ones, whose amplitudes $w_{\vec y}$ are fixed by the polynomial. The label $\vec y$ marks the product of Hamiltonian terms, $P_{\vec y}=P_{1}^{y_{1}}\cdots P_{m}^{y_{m}}$; thus $\mathcal{P}_{\ell}(H)=\sum_{\vec y}w_{\vec y}P_{\vec y}$. Second, operations on the state registers, controlled by the pilot register, apply $P_{\vec y}$ to the first state register and give
\begin{equation} \label{eq:hdqi-controlled}
  \sum_{\vec y}w_{\vec y}\ket{\vec y}_{\rm pilot}\bigl(P_{\vec y}\otimes I\bigr)\ket{\Phi^{n}}_{\rm state},
\end{equation}
in which the pilot register is entangled with the state registers. Third, a unitary disentangles the pilot register by identifying $\vec y$ from the state registers, which leaves $\ket{\Psi}$, the purification of Eq.~\eqref{eq:hdqi-rho}, on the state registers alone. HDQI is efficient under two conditions: (1) that the pilot state can be prepared efficiently on a quantum computer, and (2) that the identification of $\vec y$ can be carried out by the disentangling unitary, efficiently and unambiguously.

The second assumption is a condition on $d$, the smallest number of distinct terms of $H$ whose product is proportional to the identity, with $d=\infty$ if there is none. This number is a property of the Hamiltonian alone: it depends on which Pauli strings appear in $H$, not on their coefficients, the polynomial or the pilot state, and it can be constant in the system size, grow with it, or be infinite. The identification of $\vec y$ is unambiguous if $d>2\ell$: the operators $P_{\vec y}$ of labels with at most $\ell$ ones are then distinct up to a phase. In the language of coding theory, the labels are error strings, $P_{\vec y}$ is their syndrome under the code that the terms of $H$ define, identifying $\vec y$ is decoding~\cite{regev2009lattices}, and $d$ is the \textit{code distance} of $H$~\cite{jordan2025optimization}.

\begin{figure*}[t]
\includegraphics[width=\textwidth]{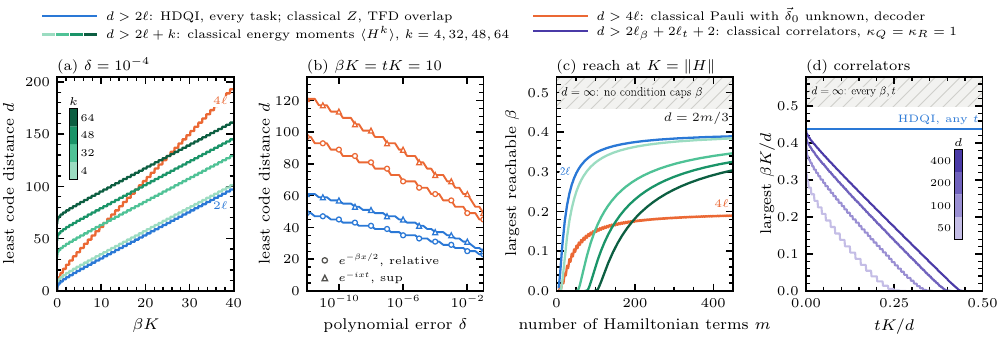}
\caption{\label{fig:frontier}%
\textbf{For expectation values at large code distance $d$, the classical algorithm matches the reach in $\beta$ of HDQI with ordinary decoding, except for Pauli observables of unknown decomposition, which reach half of it, and for correlators, whose reach in $\beta$ shrinks with time.} These results are for the symmetric split; see Sec.~\ref{sec:res-thermo} and App.~\ref{app:split} for a discussion on other splits.
Both methods use the least degree $\ell$ at which the Chebyshev truncation of
$e^{-\beta x/2}$ on $[-K,K]$ has relative error $\delta$ (Sec.~\ref{sec:res-thermo}).
(a)~Smallest $d$ versus $\beta K$ at $\delta=10^{-4}$. HDQI needs $d>2\ell$ (blue,
Assumption~\ref{as:2a}). The classical algorithm needs the same for the partition function
and the thermofield-double (TFD) overlap, Eq.~\eqref{eq:res-Z}; $d>2\ell+k$ for the $k$-th
energy moment (green, shade gives $k=4,32,48,64$), Eq.~\eqref{eq:res-moments}; and $d>4\ell$
with the decoder $D_H^{2\ell}$ for a Pauli string of unknown decomposition (orange),
Eq.~\eqref{eq:res-pullback}. All are instances of Eq.~\eqref{eq:hyp-distance}.
(b)~Smallest $d$ versus $\delta$ at $\beta K=tK=10$, with $t$ the evolution time, for
$e^{-\beta x/2}$ (relative error, circles) and $e^{-ixt}$ (supremum error, triangles),
under $d>2\ell$ (blue) and $d>4\ell$ (orange).
(c)~Largest $\beta$ that each condition of (a) admits at $\delta=10^{-4}$ and
$K=\lVert H\rVert$, Eq.~\eqref{eq:res-reach}, for the ring
$H=\sum_{i=0}^{n-1}Z_{i}Z_{i+1}+\sum_{i=0}^{r-1}X_{2i+1}$ of $n=2r$ sites (indices modulo
$n$), with $m=3r$ terms and $d=n=2m/3$.
(d)~Largest $\beta K/d$ versus $tK/d$ for the standard and Wightman correlators with
$\kappa_Q=\kappa_R=1$ (violet, shade gives $d$), which need $d>2\ell_\beta+2\ell_t+2$,
Eq.~\eqref{eq:res-corr-code}. Here $\ell_t$ is the least degree at which the Jacobi--Anger
truncation of $e^{-ixt}$ has supremum error $\delta=10^{-4}$. HDQI (blue, $d=400$) reaches the
same $\beta$ at every $t$. The hatched bands mark $d=\infty$.}
\end{figure*}

It is important to identify the cases for which HDQI offers a quantum advantage for physically motivated Hamiltonians. Some models on which it is known to run efficiently are code Hamiltonians, random spin glasses and constructed nonlocal models~\cite{schmidhuber2025hamiltonian,piveteau2026gibbs,ShangWangStilckFranca2026}, and classical algorithms can compute some relevant tasks using polynomial resources on several of them~\cite{schmidhuber2025hamiltonian,piveteau2026gibbs,zhou2026gibbs}. We therefore ask the converse question: what can a classical computer compute if, like HDQI, it can access a classical representation of the pilot state efficiently? 
In this work, we use a duality between HDQI's pilot state and its output state~\cite{shang2026homomorphic,hastings2026complexity,ShangWangStilckFranca2026}. We use the duality to compute expectation values, including any Pauli string given a classical ordinary decoder, and to sample bit strings from $\rho_{\mathcal{P}_{\ell}}$. We compare the range of applicability of these classical methods with that of HDQI for an identical Hamiltonian, polynomial and tasks (Fig.~\ref{fig:frontier} and Table~\ref{tab:task-method-small}). Finally, using the duality, we obtain a new class of Hamiltonians on which HDQI's pilot state can be efficiently prepared. We now describe each result in turn.

The classical algorithm for computing expectation values in the state $\rho_{\mathcal{P}_{\ell}}$ requires that the pilot state has an efficient classical description, for example a matrix product state. HDQI and the classical algorithm differ in the condition on $d$, the \textit{code distance} of the Hamiltonian, which must satisfy an inequality with the polynomial degree $\ell$ so that the correspondence $\ket{\vec{y}} \leftrightarrow P_{\vec{y}}$ is injective. For all tasks HDQI with ordinary decoding requires $d>2\ell$, while variants of HDQI go beyond this condition (Sec. \ref{sec:hdqi}). For the classical algorithm, we find the condition on $d$ for computing the partition function, energy moments, the expectation of any Pauli string, thermal correlators up to time linear in $d/\lVert H\rVert$ and at every time when $d=\infty$, and reduced density matrices. Additionally, we give a classical algorithm that draws computational-basis bit strings from $\rho_{\mathcal{P}_\ell}$ at a cost polynomial when only a polynomial number of products of Hamiltonian terms are diagonal in the computational basis. Each of these tasks is possible under its own condition on $d$, different and more restrictive in some cases than that of the quantum algorithm. In App.~\ref{app:list-decoder} we suggest an improvement on this condition using a classical list decoder.

When computing expectation values on thermal states, HDQI uses a polynomial $\mathcal P_\ell$ that approximates $e^{-\beta x/2}$, and the conditions in Table~\ref{tab:task-method-small} refer to this symmetric split $e^{-\beta H}=e^{-\beta H/2}e^{-\beta H/2}$. A classical computation can instead split $e^{-\beta H}$ unequally, and in the extreme case use a single pilot state whose polynomial approximates $e^{-\beta x}$. In Sec.~\ref{sec:res-thermo} we discuss the pros and cons of using different splits; namely, at fixed $d$ a computation with an asymmetric split can reach a larger $\beta$. In exchange, an error in the classically represented pilot state, which the symmetric split keeps at the same size, is amplified by a factor that can grow exponentially with system size $n$ at fixed $\beta>0$ (App.~\ref{app:split}).

Finally, we find a class of Hamiltonians, defined by a condition on their anticommutation graph, whose pilot state corresponding to $\mathcal P_\ell$ is a matrix product state of bond dimension $\ell+1$. It generalizes the two classes known before~\cite{schmidhuber2025hamiltonian,wocjan2026factorization} and enlarges the set of Hamiltonians whose pilot state can be prepared efficiently with standard techniques~\cite{schon2005sequential,melnikov2023quantum,iten2016quantum}. For anticommutation blocks of $O(\log m)$ terms the pilot state is constructed in polynomial time as a tensor network $\mathcal P_\ell(\hat{H})\ket{0}$; previous constructions for small components need quasi-polynomial preprocessing~\cite{schmidhuber2025hamiltonian,bu2026hamiltonian}.

HDQI is then more efficient than our classical computation for pilot states which can be prepared efficiently on a quantum computer but do not have an efficient classical description, for distances $2\ell<d\le4\ell$, and for eigenstate sampling, long-time correlators at finite $d$, and bit string sampling from generic Hamiltonians obeying HDQI's conditions when many products of terms are diagonal. Together, these results narrow the gap between what HDQI computes as a quantum algorithm and what can be computed classically in polynomial time and memory.

The rest of the paper is organized as follows: In Sec.~\ref{sec:hdqi} we review HDQI and its assumptions. In Sec.~\ref{sec:duality} we describe the duality between the pilot state and the output state of HDQI, and in Sec.~\ref{sec:hypotheses} we give the conditions under which each task can be performed using a polynomial-time classical algorithm. In Sec.~\ref{sec:results} we show that each task of Table~\ref{tab:task-method-small} can be carried out classically in polynomial time and memory, and under which conditions: In Sec.~\ref{sec:res-thermo} we give the conditions for efficient computation of expectation values, together with approximation errors, and in Sec.~\ref{sec:res-records} we develop a classical algorithm that samples bit strings from $p(x)=\bra{x}\rho_{\mathcal{P}_{\ell}}\ket{x}$. In Sec.~\ref{sec:classes} we use the duality to find a class of Hamiltonians with matrix-product pilot states that contains the two previously known classes~\cite{schmidhuber2025hamiltonian,bu2026hamiltonian,wocjan2026factorization}. Finally, in Sec.~\ref{sec:conclusions} we identify three regimes where HDQI outperforms our classical methods: access, code distance and output.

\begin{table*}[t]
\def\wT{0.19\textwidth}\def\wH{0.255\textwidth}\def\wE{0.33\textwidth}\def\wP{0.19\textwidth}
\def\cT{0.185\textwidth}\def\cH{0.25\textwidth}\def\cE{0.325\textwidth}\def\cP{0.185\textwidth}
\renewcommand{\task}[2]{\parbox[c][#1][c]{\cT}{\raggedright #2}}
\caption{\label{tab:task-method-small} Comparison of HDQI against the classical algorithm, on the
tasks where the two methods part. Both classical and quantum columns use an ordinary decoder, Condition~\ref{hyp:Dec}, which returns a single label; a list decoder relaxes the classical requirements while relative decoding relaxes the quantum requirements. The code condition is written in each HDQI and exact-access cell,
along with the output of HDQI or the calls that the classical algorithm makes. The last column gives
the error that approximate access, within relative error $\eta$ of the pilot state, adds to the exact
classical value. The observable is a product of $\kappa$ Hamiltonian terms, with the product known
unless specified otherwise. For the standard and
Wightman correlators $G_{\beta,\tau}(t)$ (Eq.~\ref{eq:res-corr}, Sec.~\ref{sec:res-thermo}), $\ell_\beta$ is the degree of the polynomial that approximates $e^{-\beta x/2}$, $\ell_t$ is the degree of the polynomial that approximates $e^{-ixt}$ within $\varepsilon$, and $\kappa_Q$ and $\kappa_R$ count the terms in $Q$ and $R$. For bit-string sampling, $N$ is the number of products of at most $2\ell$ terms that are diagonal in the computational basis (or equivalently, the number of elements in the code $\mathcal{C}_X$ of Eq~\ref{eq:res-CX}). It is polynomial when such products are few and exponential when $H$ has an extensive diagonal part. $w_X\le2\ell$ is the largest weight that the sampler needs for one of these products. Assumptions~\ref{as:1},
\ref{as:2a} and~\ref{as:2b} are stated in Sec.~\ref{sec:hdqi}, the access hypotheses and the operations
(O1)--(O4) in Sec.~\ref{sec:hyp-access}, the code conditions and the decoder in
Sec.~\ref{sec:hyp-code}, and the count $N$ in Sec.~\ref{sec:res-records}; each classical cell
is derived in Sec.~\ref{sec:results}. TFD: thermofield double (Sec.~\ref{sec:res-thermo}). For thermal states, the two classical columns assume the symmetric split $e^{-\beta H}=e^{-\beta H/2}e^{-\beta H/2}$ that HDQI prepares. An asymmetric split (Sec.~\ref{sec:res-thermo}) enables a lower code distance and multiplies the access error by a factor that can grow exponentially with $n$.}
\footnotesize\setlength{\tabcolsep}{1.2pt}\renewcommand{\arraystretch}{1.0}
\begin{tabular}{@{}p{\wT}p{\wH}p{\wE}p{\wP}@{}}
 & \parbox[t]{\cH}{\centering HDQI with ordinary decoding\\ on a quantum computer\\[2pt]\sub{Assumption~\ref{as:1}, a pilot-state circuit;\\ Assumptions \ref{as:2a} and~\ref{as:2b}, a coherent\\ weight-$\ell$ decoder}} & \parbox[t]{\cE}{\centering classical, exact access\\ with ordinary decoding\\ Condition~\ref{hyp:H1C}\\[2pt]\sub{code condition $\cdot$ calls to the decoder\\ and to (O1)--(O4)}} & \parbox[t]{\cP}{\centering classical,\\ approximate access\\ Condition~\ref{hyp:H1Ceta}\\[2pt]\sub{error added to the exact\\ value; pilot within\\ relative error $\eta$}} \\[6pt]\hline
\rule{0pt}{3pt} & & & \\[-6pt]
\task{34pt}{partition function, free energy\\\sub{\cite{hastings2026complexity,schmidhuber2025hamiltonian}}} & \cell{fill2l}{34pt}{\cH}{$d>2\ell$\\\sub{proposed in \cite{schmidhuber2025hamiltonian}, no guarantee}} & \cell{fill2l}{34pt}{\cE}{$d>2\ell$\\\sub{one call to (O1)}} & \cell{white}{34pt}{\cP}{relative $2\eta+\eta^{2}$} \\\noalign{\vskip 2.5pt}
\task{25pt}{TFD overlap between\\ couplings $\mathbf{c}$ and $\mathbf{c}'$} & \cell{fill2l}{25pt}{\cH}{$d>2\max(\ell,\ell')$\\\sub{swap test, $O(\epsilon^{-2})$ shots}} & \cell{fill2l}{25pt}{\cE}{$d>2\max(\ell,\ell')$\\\sub{one call to (O3), two to (O1)}} & \cell{white}{25pt}{\cP}{additive $2(\eta+\eta')$} \\\noalign{\vskip 2.5pt}
\task{25pt}{internal energy $\langle H\rangle$\\\sub{\cite{schmidhuber2025hamiltonian,shang2026homomorphic,hastings2026complexity}}} & \cell{fill2l}{25pt}{\cH}{$d>2\ell$\\\sub{measure, $O(\epsilon^{-2})$ shots}} & \cell{fillfixed}{25pt}{\cE}{$d>2\ell+1$\\\sub{$m$ calls to (O2)}} & \cell{white}{25pt}{\cP}{$+\,2K\eta$} \\\noalign{\vskip 2.5pt}
\task{25pt}{energy moments $\langle H^{k}\rangle$\\\sub{\cite{shang2026homomorphic}}} & \cell{fill2l}{25pt}{\cH}{$d>2\ell$\\\sub{measure $H^{k}$, $O(\epsilon^{-2})$ shots}} & \cell{fillfixed}{25pt}{\cE}{$d>2\ell+k$\\\sub{$k$ calls to (O4)}} & \cell{white}{25pt}{\cP}{$+\,2\eta K^{k}$} \\\noalign{\vskip 2.5pt}
\task{34pt}{Pauli $Q$, product of $\kappa$ terms\\\sub{\cite{shang2026homomorphic,schmidhuber2025hamiltonian}}} & \cell{fill2l}{34pt}{\cH}{$d>2\ell$\\\sub{$O(\epsilon^{-2})$ shots}} & \cell{fillfixed}{34pt}{\cE}{$d>2\ell+\kappa$\\\sub{one call to (O2)}} & \cell{white}{34pt}{\cP}{$+\,2\eta$} \\\noalign{\vskip 2.5pt}
\task{25pt}{Any Pauli $Q$} & \cell{fill2l}{25pt}{\cH}{$d>2\ell$\\\sub{$O(\epsilon^{-2})$ shots}} & \cell{filldec}{25pt}{\cE}{$d>4\ell$\\\sub{one decoder call, one call to (O2)}} & \cell{white}{25pt}{\cP}{$+\,2\eta$} \\\noalign{\vskip 2.5pt}
\task{34pt}{reduced density matrix\\ of a set $A$ of qubits} & \cell{fill2l}{34pt}{\cH}{$d>2\ell$\\\sub{shadow tomography,\\ $O(4^{|A|}|A|\log n/\epsilon^{2})$ shots \cite{huang2020predicting}}} & \cell{filldec}{34pt}{\cE}{$d>4\ell$\\\sub{$4^{|A|}$ decoder calls,\\ at most $4^{|A|}$ calls to (O2)}} & \cell{white}{34pt}{\cP}{trace distance $\leq\eta$} \\\noalign{\vskip 2.5pt}
\task{52pt}{thermal correlators:\\ standard $\tfrac12\langle\{Q(t),R\}\rangle_\beta$\\ and Wightman $G_{\beta,\beta/2}(t)$\\\sub{\cite{kubo1957statistical,foini2019eth,parker2019universal}}} & \cell{fill2l}{52pt}{\cH}{$d>2\ell_\beta$\\\sub{HDQI at $e^{-\beta x/2}$, then Hamiltonian\\ simulation to any $t$~\cite{low2017optimal}}} & \cell{fillgrow}{52pt}{\cE}{$d>2\ell_\beta+2\ell_t+\kappa_Q+\kappa_R$\\\sub{short $t$ unless $d=\infty$\\ $2\ell_t$ calls to (O4), one to (O3), one to (O1)}} & \cell{white}{52pt}{\cP}{$+\,2\eta+2\varepsilon$\\$+\,O(\eta\varepsilon,\varepsilon^{2})$} \\\noalign{\vskip 2.5pt}
\task{25pt}{bit-string sampling\\ (computational basis)} & \cell{fill2l}{25pt}{\cH}{$d>2\ell$\\\sub{measure}} & \cell{fillcx}{25pt}{\cE}{$d>2\ell+w_X$\\\sub{cost $O(nN)$, $N$ calls to (O2)}} & \cell{white}{25pt}{\cP}{total variation $\leq\eta$} \\\noalign{\vskip 2.5pt}
\task{25pt}{eigenstate sampling\\\sub{\cite{schmidhuber2025hamiltonian,piveteau2026gibbs,shang2026homomorphic}}} & \cell{fill2l}{25pt}{\cH}{$d>2\ell$\\\sub{phase estimation}} & \cell{fillnone}{25pt}{\cE}{not reached} & \cell{fillnone}{25pt}{\cP}{---} \\\noalign{\vskip 2.5pt}
\end{tabular}
\par\vspace{6pt}\begin{tabular}{@{}ll@{\hspace{14pt}}ll@{}}
\setlength{\fboxsep}{0pt}\colorbox{fill2l}{\rule{0pt}{7pt}\hspace{14pt}} & $d>2\ell$, the condition HDQI prepares under & \setlength{\fboxsep}{0pt}\colorbox{fillfixed}{\rule{0pt}{7pt}\hspace{14pt}} & $d>2\ell+c$, a fixed surplus $c=1$, $k$ or $\kappa$ \\
\setlength{\fboxsep}{0pt}\colorbox{fillgrow}{\rule{0pt}{7pt}\hspace{14pt}} & $d>2\ell_\beta+2\ell_t+\kappa_Q+\kappa_R$, degree $\ell_t$ growing with $t$ & \setlength{\fboxsep}{0pt}\colorbox{filldec}{\rule{0pt}{7pt}\hspace{14pt}} & $d>4\ell$ and a weight-$2\ell$ decoder \\
\setlength{\fboxsep}{0pt}\colorbox{fillcx}{\rule{0pt}{7pt}\hspace{14pt}} & $d>2\ell+w_X$, cost set by the count $N$ of the code $\mathcal{C}_X$ & \setlength{\fboxsep}{0pt}\colorbox{fillnone}{\rule{0pt}{7pt}\hspace{14pt}} & not reached \\
\end{tabular}
\end{table*}

\section{Hamiltonian decoded quantum interferometry}
\label{sec:hdqi}
We review HDQI, its assumptions, and the classical \textit{code} on which it relies. Consider $n$ qubits and the Hamiltonian
\begin{equation}
  H=\sum_{i=1}^{m}c_iP_i,\qquad c_i\in\mathbb{R},
  \label{eq:hdqi-H}
\end{equation}
where $m$ is polynomial in $n$ and $P_1,\dots,P_m$ are distinct $n$-qubit Pauli
strings in a fixed order. For a polynomial
$\mathcal{P}_{\ell}(x)=\sum_{k=0}^{\ell}a_kx^k$ of degree $\ell$ with $a_k\in\mathbb C$, Hamiltonian decoded
quantum interferometry (HDQI), introduced in Ref.~\cite{schmidhuber2025hamiltonian}
for $c_i=\pm1$ and extended to real $c_i$ in Ref.~\cite{bu2026hamiltonian}, prepares the state $\rho_{\mathcal{P}_{\ell}}$ of Eq.~\eqref{eq:hdqi-rho} by preparing its purification
\begin{align}
  \ket{\Psi}
  &=\frac{2^{n/2}}{\sqrt{\mathrm{Tr}\,\mathcal{P}_{\ell}(H)^{\dagger}\mathcal{P}_{\ell}(H)}}
    \bigl(\mathcal{P}_{\ell}(H)\otimes I\bigr)\ket{\Phi^n}\nonumber\\
  &=\frac{1}{\sqrt{\mathrm{Tr}\,\mathcal{P}_{\ell}(H)^{\dagger}\mathcal{P}_{\ell}(H)}}
    \sum_{\lambda}\mathcal{P}_{\ell}(\lambda)\ket{\lambda}\ket{\bar\lambda}.
  \label{eq:hdqi-Psi}
\end{align}
Here $\ket{\Phi^n}=2^{-n/2}\sum_{\vec x\in\mathbb{F}_2^n}\ket{\vec x}\ket{\vec x}$
is the maximally entangled state of two $n$-qubit registers, $\{\ket{\lambda}\}$
is an orthonormal eigenbasis of $H$ with $H\ket{\lambda}=\lambda\ket{\lambda}$,
and $\ket{\bar\lambda}$ is the complex conjugate of $\ket{\lambda}$ in the
computational basis, so that
$\ket{\Phi^n}=2^{-n/2}\sum_{\lambda}\ket{\lambda}\ket{\bar\lambda}$. Tracing out
the second register of $\ket{\Psi}$ gives $\rho_{\mathcal{P}_{\ell}}$.

For $\vec y\in\mathbb{F}_2^m$ let $P_{\vec y}=P_1^{y_1}P_2^{y_2}\cdots P_m^{y_m}$,
and let $|\vec y|$ denote the Hamming weight of $\vec y$. Expanding
$\mathcal{P}_{\ell}(H)$ in powers of $H$ and reordering every product of Hamiltonian
terms by increasing index, using $P_i^2=I$ and $P_iP_j=\pm P_jP_i$, gives the
symmetric expansion~\cite{schmidhuber2025hamiltonian,bu2026hamiltonian}
\begin{equation}
  \mathcal{P}_{\ell}(H)=\sum_{|\vec y|\le\ell}\omega_{\vec y}P_{\vec y},
  \qquad \omega_{\vec y}\in\mathbb{C}.
  \label{eq:hdqi-expansion}
\end{equation}
A product of $k$ terms reorders to $\pm P_{\vec y}$ with $|\vec y|\le k\le\ell$,
which is why the sum stops at weight $\ell$.

\begin{assumption}[pilot state]\label{as:1}
A quantum circuit with a number of gates
polynomial in $n$ prepares the $m$-qubit normalized pilot state
\begin{equation}
  \ket{\omega}=\frac{1}{\mathcal{N}}\sum_{|\vec y|\le\ell}\omega_{\vec y}\ket{\vec y},
  \qquad
  \mathcal{N}^2=\sum_{|\vec y|\le\ell}|\omega_{\vec y}|^2 .
  \label{eq:hdqi-pilot}
\end{equation}
\end{assumption}

Every $n$-qubit Pauli operator $P$ is proportional to $X^{\vec u}Z^{\vec w}$ for
unique $\vec u,\vec w\in\mathbb{F}_2^n$, where
$X^{\vec u}=X_1^{u_1}\otimes\cdots\otimes X_n^{u_n}$ and
$Z^{\vec w}=Z_1^{w_1}\otimes\cdots\otimes Z_n^{w_n}$. Its symplectic
representation is $\Symp(P)=(\vec u,\vec w)^{\mathsf T}\in\mathbb{F}_2^{2n}$.
Two Pauli operators have equal symplectic representations if and only if they
are proportional, and the relation
$Z^{\vec w}X^{\vec u'}=(-1)^{\vec w\cdot\vec u'}X^{\vec u'}Z^{\vec w}$ gives
$\Symp(PQ)=\Symp(P)+\Symp(Q)$, with addition modulo 2. With the $2n\times m$
binary matrix
\begin{equation}
  B^{\mathsf T}=\bigl(\Symp(P_1)\,\big|\,\Symp(P_2)\,\big|\cdots\big|\,\Symp(P_m)\bigr),
  \label{eq:hdqi-BT}
\end{equation}
it follows that $\Symp(P_{\vec y})=B^{\mathsf T}\vec y$, and hence
$P_{\vec y_1}\propto P_{\vec y_2}$ if and only if
$B^{\mathsf T}(\vec y_1+\vec y_2)=0$. The matrix $B^{\mathsf T}$ is the
parity-check matrix of a binary linear code of length $m$, the symplectic code of
$H$, and $B^{\mathsf T}\vec y$ is the syndrome of $\vec y$.

\setcounter{assumption}{1}\renewcommand{\theassumption}{\arabic{assumption}a}\renewcommand{\theHassumption}{\arabic{assumption}a}
\begin{assumption}[code]\label{as:2a}
If $|\vec y_1|,|\vec y_2|\le\ell$ and
$P_{\vec y_1}\propto P_{\vec y_2}$, then $\vec y_1=\vec y_2$; that is, every
product of at most $\ell$ Hamiltonian terms is a distinct Pauli string.
\end{assumption}

\noindent Assumption~\ref{as:2a} is equivalent to $d>2\ell$ with $d$ the least number of Hamiltonian terms that multiply to the identity. If two different labels $\vec y_1,\vec y_2$ of weight at most $\ell$ had $P_{\vec y_1}\propto P_{\vec y_2}$, the product $P_{\vec y_1}P_{\vec y_2}$ would be proportional to $I$, a product of at most $2\ell$ distinct terms equal to the identity, so $d\le2\ell$. Thus if no such choice exists, $d>2\ell$. Conversely, suppose $d\le 2\ell$, so that some $d$ distinct terms multiply to a multiple of the identity, and split these terms into two disjoint groups of $\lceil d/2\rceil$ and $\lfloor d/2\rfloor$ terms, labeled $\vec y_1$ and $\vec y_2$, each of weight at most $\ell$. Because the groups are disjoint, $P_{\vec y_1}P_{\vec y_2}$ is, up to a sign, the product of all $d$ terms and hence proportional to $I$; multiplying on the right by $P_{\vec y_2}$, whose square is proportional to $I$, gives $P_{\vec y_1}\propto P_{\vec y_2}$, so two different labels of weight at most $\ell$ name the same Pauli string up to a phase, which Assumption 2a forbids.

The algorithm acts on an $m$-qubit register $A$ and two $n$-qubit registers $B$
and $C$, initialized in $\ket{\omega}_A\ket{\Phi^n}_{BC}$. Applying, for
$i=m,m-1,\dots,1$, the Pauli string $P_i$ to $B$ controlled on the $i$th qubit
of $A$ gives Eq.~\eqref{eq:hdqi-controlled}.  
The coherent Bell measurement
\begin{equation}
  U=\mathrm{SWAP}_{B\leftrightarrow C}\,(\mathrm{Had}^{\otimes n}\otimes I)\,
  \mathrm{CX}_{B\to C},
  \label{eq:hdqi-bell}
\end{equation}
with $\mathrm{Had}$ the Hadamard gate and $\mathrm{CX}_{B\to C}$ a CNOT from each
qubit of $B$ to the corresponding qubit of $C$, maps
$(X^{\vec u}Z^{\vec w}\otimes I)\ket{\Phi^n}$ to
$(-1)^{\vec u\cdot\vec w}\ket{\vec u}_B\ket{\vec w}_C$ and takes
state~\eqref{eq:hdqi-controlled} to
\begin{equation}
  \frac{1}{\mathcal{N}}\sum_{|\vec y|\le\ell}\omega_{\vec y}\gamma_{\vec y}
  \ket{\vec y}_A\ket{B^{\mathsf T}\vec y}_{BC},
  \label{eq:hdqi-syndrome}
\end{equation}
with $\gamma_{\vec y}=\phi_{\vec y}(-1)^{\vec u\cdot\vec w}$ for
$P_{\vec y}=\phi_{\vec y}X^{\vec u}Z^{\vec w}$, so that
$|\gamma_{\vec y}|=1$.

Register $A$ still records which product $P_{\vec y}$ acted on $B$. The terms of Eq.~\eqref{eq:hdqi-expansion} add
coherently only if $A$ is returned to a fixed state, independent of $\vec y$,
which requires computing $\vec y$ from registers $BC$. In
state~\eqref{eq:hdqi-syndrome} these registers hold the syndrome
$B^{\mathsf T}\vec y$, so this computation is syndrome decoding of the
symplectic code for errors of weight at most $\ell$. 

\setcounter{assumption}{1}\renewcommand{\theassumption}{\arabic{assumption}b}\renewcommand{\theHassumption}{\arabic{assumption}b}
\begin{assumption}[decoder]\label{as:2b}
A quantum circuit with a number of gates
polynomial in $n$ implements $D_H^{(\ell)}$:
\begin{equation}
  D_H^{(\ell)}\ket{\vec y}_A\ket{B^{\mathsf T}\vec y}_{BC}
  =\ket{0}_A\ket{B^{\mathsf T}\vec y}_{BC},\qquad |\vec y|\le\ell.
  \label{eq:hdqi-decoder}
\end{equation}
\end{assumption}
\noindent A classical algorithm that computes $\vec y$ from
$B^{\mathsf T}\vec y$ in time polynomial in $n$ provides such a circuit.

Applying $D_H^{(\ell)}$ to state~\eqref{eq:hdqi-syndrome} gives
\begin{equation}
  \ket{0}_A\otimes\frac{1}{\mathcal{N}}\sum_{|\vec y|\le\ell}
  \omega_{\vec y}\gamma_{\vec y}\ket{B^{\mathsf T}\vec y}_{BC},
  \label{eq:hdqi-decoded}
\end{equation}
and the inverse Bell measurement $U^{\dagger}$ leaves $A$ in $\ket{0}_A$ and
$BC$ in
\begin{equation}
  \frac{1}{\mathcal{N}}\sum_{|\vec y|\le\ell}
  \omega_{\vec y}\bigl(P_{\vec y}\otimes I\bigr)\ket{\Phi^n}_{BC},
  \label{eq:hdqi-final}
\end{equation}
which by Eq.~\eqref{eq:hdqi-expansion} equals
$\mathcal{N}^{-1}(\mathcal{P}_{\ell}(H)\otimes I)\ket{\Phi^n}_{BC}$. 

In summary, HDQI takes four inputs:  a polynomial $\mathcal{P}_{\ell}$ of degree $\ell$, a Pauli Hamiltonian $H$ in which no product of fewer than $2\ell+1$ distinct terms is proportional to the identity (code distance $d>2\ell$), a quantum circuit that prepares the normalized pilot state of Eq.~(\ref{eq:hdqi-pilot}) in polynomial time, and the coherent decoder of Eq.~(\ref{eq:hdqi-decoder}), which also runs in polynomial time. Its output is the purification of Eq.~(\ref{eq:hdqi-Psi}), whose reduced state is $\rho_{\mathcal{P}_{\ell}}$ of Eq.~(\ref{eq:hdqi-rho}).

Variants of HDQI relax the condition $d>2\ell$ of
Assumption~\ref{as:2a}~\cite{schmidhuber2025hamiltonian,bu2026hamiltonian,shang2026homomorphic,ShangWangStilckFranca2026,piveteau2026gibbs}.
In this paper, HDQI denotes the protocol described in this section.

\section{The Duality between the pilot register and the state register}
\label{sec:duality}
Our classical algorithm rests on two results: a duality between the Hamiltonian and the pilot state \cite{shang2026homomorphic}, given in this section for clarity, and the conditions under which the pilot state can be computed classically, given in Sec.~\ref{sec:hypotheses}. Together they solve the tasks of Table~\ref{tab:task-method-small}: expectation values of observables in the output state of HDQI, inner products of quantum states, reduced density matrices of small subsystems, correlation functions, and bit-string sampling. The duality holds for every Pauli Hamiltonian and every polynomial, with no further assumption: it writes the pilot state as a polynomial of a second Hamiltonian, $\hat{H}$, applied to a simple reference state.

The classical algorithm works on the register that holds HDQI's pilot state. Let
$\mathcal G=(\mathbb C^{2})^{\otimes m}$ be the register $A$ of
Sec.~\ref{sec:hdqi}, one qubit per Hamiltonian term in the order of
Eq.~\eqref{eq:hdqi-H}, with computational basis
$\{\ket{\vec y}\}_{\vec y\in\mathbb F_{2}^{m}}$. We call it the pilot register.
On $\mathcal G$ we write $X_{i}$ and $Z_{i}$ for the Pauli matrices on qubit $i$,
and for $\vec\delta\in\mathbb F_{2}^{m}$ and $S\subseteq\{1,\dots,m\}$
\begin{equation}
  X^{\vec\delta}Z^{S}\ket{\vec y}
  =(-1)^{\sum_{j\in S}y_{j}}\ket{\vec y+\vec\delta},
  \label{eq:gen-XZ}
\end{equation}
where $X^{\vec\delta}:=\bigotimes_{i:\delta_{i}=1}X_{i}$ and $Z^{S}:=\bigotimes_{j\in S}Z_{j}$.
For Pauli strings $P$ and $Q$ the commutation bit $\lambda(P,Q)\in\mathbb F_{2}$
is defined by $PQ=(-1)^{\lambda(P,Q)}QP$, and $\lambda_{ij}:=\lambda(P_{i},P_{j})$.
The set $T_{i}:=\{j<i:\lambda_{ij}=1\}$ collects the earlier terms that
anticommute with $P_{i}$, and $T(\vec\delta)$ is the symmetric difference of the
sets $T_{i}$ with $\delta_{i}=1$.

The linear map
\begin{equation}
  V:\mathcal G\to\mathcal B(\mathcal H),\qquad V\ket{\vec y}:=P_{\vec y}
  \label{eq:gen-V}
\end{equation}
is implemented in HDQI as the layer of controlled Pauli strings
that produces state~\eqref{eq:hdqi-controlled}. A product of Hamiltonian terms acting on the image of $V$ is equivalent to acting with a single Pauli string on register $A$:
\begin{equation}
    P_{\vec\delta}\,V=V\,X^{\vec\delta}Z^{T(\vec\delta)}
  \qquad\text{for every }\vec\delta\in\mathbb F_{2}^{m}.
  \label{eq:gen-lift}
\end{equation}
This is true for any $H$. To see why, apply each side to $\ket{\vec y}$. Note that one can reorder $P_{i}P_{\vec y}$ by moving $P_{i}$ past $P_{1}^{y_{1}}\cdots P_{i-1}^{y_{i-1}}$, which multiplies it by
$(-1)^{\sum_{j\in T_{i}}y_{j}}$, the eigenvalue of $Z^{T_{i}}$ on $\ket{\vec y}$,
and then $P_{i}P_{i}^{y_{i}}=P_{i}^{y_{i}+1}$ toggles bit $i$, which is $X_{i}$. A product of several terms adds no further sign, because $Z^{T_{i}}$ acts only on qubits before $i$ and the $X$ factors of later terms therefore commute with it. The same lift appears in Refs.~\cite{shang2026homomorphic,hastings2026complexity,ShangWangStilckFranca2026}. 
Taking $\vec\delta=e_{i}$ in Eq.~\eqref{eq:gen-lift} and summing as in Eq.~\eqref{eq:hdqi-H}
gives
\begin{equation}
  H\,V=V\,\hat H,
  \qquad
  \hat H:=\sum_{i=1}^{m}c_{i}X_{i}Z^{T_{i}}.
  \label{eq:gen-Hhat}
\end{equation}
The operator $\hat H$ is Hermitian, since $i\notin T_{i}$, and is a sum of $m$
Pauli strings on $m$ qubits, written down in $O(m^{2}n)$ operations. Each term of
$H$ becomes a spin flip on the qubit that labels it, dressed by a string of $Z$'s
on the earlier terms that anticommute with it, so the strings $Z^{T_{i}}$ carry
the anticommutation structure of $H$. For a commuting $H$ every $T_{i}$ is empty
and $\hat H=\sum_{i}c_{i}X_{i}$.

\begin{figure*}[t]
\includegraphics[width=0.78\textwidth]{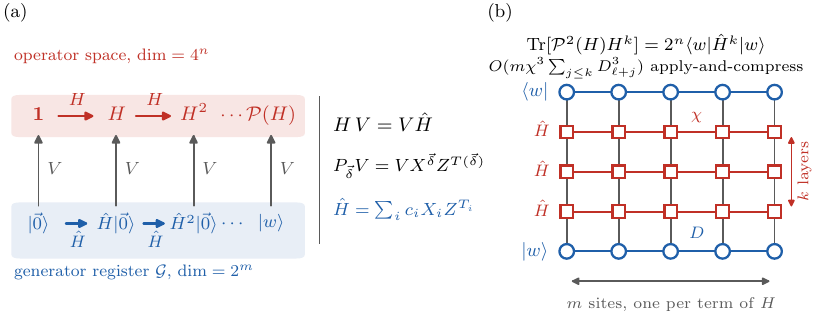}
\caption{\label{fig:source}%
\textbf{The pilot register.} (a)~Upper rail: the powers of $H$ in the
$4^{n}$-dimensional operator space. Lower rail: the same sequence on the $m$-qubit
register $\mathcal G$, generated by the $m$-term Pauli operator $\hat H$ of
Eq.~\eqref{eq:gen-Hhat} from $V\ket{\vec 0}=\mathbf 1$. Every rung commutes,
$HV=V\hat H$, and every ordered product lifts by Eq.~\eqref{eq:gen-lift}. The
vector $\omega:=\mathcal{P}_{\ell}(\hat H)\ket{\vec 0}=\mathcal N\ket{\omega}$ is the
unnormalized pilot state. (b)~For a pilot state held as a matrix product state of
bond dimension $D$, the energy moment $\mathrm{Tr}[\mathcal{P}_{\ell}(H)^{\dagger}H^{k}\mathcal{P}_{\ell}(H)]$ is the
contraction of $k$ layers of $\hat H$, a matrix product operator of bond dimension
$\chi\le m$, between two copies of $\ket{\omega}$ (Sec.~\ref{sec:res-thermo}). Applied
and compressed one layer at a time, it costs
$O\big(m\chi^{3}\sum_{j\le k}D_{\ell+j}^{3}\big)$ operations, where
$D_{\ell+j}$ bounds the Schmidt rank of polynomials of degree $\ell+j$ in
$\hat H$ applied to $\ket{\vec 0}$. No object of dimension $4^{n}$ is formed.}
\end{figure*}

Since $V\ket{\vec 0}=I$, applying Eq.~\eqref{eq:gen-Hhat} $k$ times gives
$H^{k}=V\hat H^{k}\ket{\vec 0}$, and hence
$\mathcal{P}_{\ell}(H)=V\mathcal{P}_{\ell}(\hat H)\ket{\vec 0}$. Each term of $\hat H$ toggles one
bit, so $\mathcal{P}_{\ell}(\hat H)\ket{\vec 0}$ is supported on labels of weight at most
$\ell$. The pilot state is therefore
\begin{equation}
  \mathcal{P}_{\ell}(\hat H)\ket{\vec 0}=\sum_{|\vec y|\le\ell}\omega_{\vec y}\ket{\vec y}
  =\mathcal N\ket{\omega},
  \qquad
  \omega_{\vec y}=\bra{\vec y}\mathcal{P}_{\ell}(\hat H)\ket{\vec 0} .
  \label{eq:gen-pilot}
\end{equation}
References~\cite{schmidhuber2025hamiltonian,bu2026hamiltonian} define the pilot
amplitudes through $\beta$-functions, sums over all orderings of a multiset of
Hamiltonian terms of the sign that sorting each ordering produces.
Equation~\eqref{eq:gen-pilot} identifies the $\beta$-function of order $k$ with
the matrix element $\bra{\vec y}\hat H^{k}\ket{\vec 0}$.
In Fig.~\ref{fig:source}(a) we draw the two sides of Eq.~\eqref{eq:gen-Hhat}.

\section{Conditions for efficient classical computations}
\label{sec:hypotheses}
Four conditions, of two types, make the tasks of Table~\ref{tab:task-method-small} classically computable. The first type concerns access to the pilot state. In Sec.~\ref{sec:hyp-access} we define when a classical computer holds an efficient representation of the pilot state and when it has approximate access to it, together with four primitive operations, (O1)--(O4), that this access supports. For a matrix product state, a classical description of this kind also yields a polynomial-time quantum circuit that prepares the pilot state, as Assumption~\ref{as:1} requires. The second type concerns the code. In Sec.~\ref{sec:hyp-code} we give the counterparts of Assumptions~\ref{as:2a} and~\ref{as:2b}: a condition on the symplectic code of $H$ that generalizes Assumption~\ref{as:2a}, and the existence of a classical decoder for that code, which only some of the tasks require.
\subsection{Access to the pilot state}
\label{sec:hyp-access}

We can build a
classical description of the pilot state from the strings $P_{i}$, the
couplings $c_{i}$ and the coefficients of $\mathcal{P}_{\ell}$, never forming an object of dimension
$4^{n}$.

\begin{Condition}[access]\label{hyp:H1C}
For a class $\mathcal C$
of classical descriptions of vectors of $\mathcal G$ and a degree $\ell$,
the pilot state $\mathcal{P}_{\ell}(\hat H)|\vec 0\rangle$ has a description in $\mathcal C$ that is built from
$(\{P_{i}\},\mathbf c,\mathcal{P}_{\ell})$ in time and memory polynomial in $m,\ell$, and further operations needed for specific tasks run on these descriptions in time and memory polynomial in $m,\ell$.
\end{Condition}

\noindent The primitive operations that the class  may provide for states $\ket{\psi},\ket{\phi} \in \mathcal C$ are:
(O1) the norm $\langle\psi\vert\psi\rangle$, which gives $\mathcal N$ and with it
the partition function;
(O2) a Pauli expectation $\bra{\psi}X^{\vec\delta}Z^{S}\ket{\psi}$, which gives
thermal expectation values, reduced density matrices and the Fourier coefficients
of measurement records;
(O3) the matrix element $\bra{\psi}X^{\vec\delta}Z^{S}\ket{\phi}$ between two
members of $\mathcal C$, which gives overlaps across couplings and correlators
built from two polynomials;
(O4) the application of $\hat H$ such that the result is again in $\mathcal C$, which gives
energy moments. The algorithm can also be applied as an approximation:

\begin{Condition}[approximate access]\label{hyp:H1Ceta}
The same
as Condition~\ref{hyp:H1C}, except that the description held for
$\mathcal{P}_{\ell}(\hat H)\ket{\vec 0}$ is one of a vector $\tilde w$ with
\begin{equation}
  \eta:=\frac{\big\lVert\tilde w-\mathcal{P}_{\ell}(\hat H)\ket{\vec 0}\big\rVert}
  {\big\lVert\mathcal{P}_{\ell}(\hat H)\ket{\vec 0}\big\rVert}\ll 1 .
  \label{eq:hyp-eta}
\end{equation}
\end{Condition}

Every normalized quantity is then controlled by $\eta$. Let $\theta$ be the angle
between $\tilde w$ and $w:=\mathcal{P}_{\ell}(\hat H)\ket{\vec 0}$ in $\mathcal G$. Every
vector on the ray through $\tilde w$, $\tilde w$ included, lies at distance at least
$\lVert w\rVert\sin\theta$ from $w$, so $\sin\theta\le\eta$. For the normalized states
$\ket{\omega}$ and $\ket{\tilde\omega}$ the trace distance is $\sin\theta$, and
therefore
\begin{equation}
  \big|\bra{\tilde\omega}A\ket{\tilde\omega}-\bra{\omega}A\ket{\omega}\big|\le2\eta
  \label{eq:res-stability}
\end{equation}
for every operator $A$ on $\mathcal G$ with $\lVert A\rVert\le1$ \cite{shang2026homomorphic}. By the triangle
inequality, $\lVert\tilde w\rVert/\lVert w\rVert\in[1-\eta,1+\eta]$, so the norm
$\mathcal N^{2}$ moves by a relative $2\eta+\eta^{2}$. Both bounds use only the length
of $\tilde w-w$ in $\mathcal G$, and not how the class $\mathcal C$ represents the
vectors, so they hold in every class.

The approximate pilot state also describes an actual state. Let $\Pi_{\ell}$ project
onto labels of weight at most $\ell$. Since $\Pi_{\ell}w=w$, the vector
$\psi:=\Pi_{\ell}\tilde w$ satisfies
$\lVert\psi-w\rVert=\lVert\Pi_{\ell}(\tilde w-w)\rVert\le\eta\lVert w\rVert$. It
defines the density matrix $\sigma:=MM^{\dagger}/\mathrm{Tr}\,MM^{\dagger}$ with
$M:=V\psi$, the reduced state of the purification $(M\otimes I)\ket{\Phi^{n}}$, as
$\rho_{\mathcal{P}_{\ell}}$ is that of $(\mathcal{P}_{\ell}(H)\otimes I)\ket{\Phi^{n}}$. Under
Assumption~\ref{as:2a}, $V$ preserves inner products between vectors of weight at most
$\ell$. Since the inner product of purifications is proportional to the inner product of the operators $\bra{\Phi^{n}} \mathcal{P}_{\ell}(H) M^\dagger \otimes I \ket{\Phi^{n}} \propto \mathrm{Tr}(\mathcal{P}_{\ell}(H) M^\dagger)$, the two purifications enclose the same angle as $\psi$ and $w$, whose
sine is at most $\eta$. Since the best measurement on both registers distinguishes states at least as well as the best measurement on one, tracing out a register does not increase the trace
distance,
$\tfrac12\lVert\sigma-\rho_{\mathcal{P}_{\ell}}\rVert_{1}\le\eta$. The projection is needed
because $V$ preserves inner products only up to weight $\ell$, and $\tilde w$ may have
weight above $\ell$. When $\psi$ has a description in $\mathcal C$, as it does for
matrix product states, the formulas of Sec.~\ref{sec:results}, evaluated on $\psi$,
return exact expectation values of $\sigma$.

For a matrix product state
of bond dimension $D$, (O1) to (O3) cost $O(mD^{3})$ operations, and (O4) is the
application of the matrix product operator of $\hat H$, of bond dimension
$\chi\le m$, followed by compression. A matrix product state of bond dimension
polynomial in $m$ is prepared by a circuit of polynomial
size~\cite{schon2005sequential,melnikov2023quantum}, so a pilot state in this class
also satisfies Assumption~\ref{as:1}. Most pilot states for which Assumption~\ref{as:1} has been
established are matrix product states of polynomial bond
dimension~\cite{schmidhuber2025hamiltonian,bu2026hamiltonian,wocjan2026factorization}.

\subsection{Code distance}
\label{sec:hyp-code}

Under the operator inner
product $(A,B):=2^{-n}\mathrm{Tr}\,A^{\dagger}B$, defined such that the norm of a unitary operator is 1, distinct Pauli strings are
orthonormal, so $(P_{\vec y_{1}},P_{\vec y_{2}})$ has modulus one when
$P_{\vec y_{1}}\propto P_{\vec y_{2}}$ and vanishes otherwise. For two label
weights $\ell_{1}$ and $\ell_{2}$:

\begin{Condition}[code]\label{hyp:C}
If
$|\vec y_{1}|\le\ell_{1}$, $|\vec y_{2}|\le\ell_{2}$ and
$P_{\vec y_{1}}\propto P_{\vec y_{2}}$, then $\vec y_{1}=\vec y_{2}$. We denote this condition as $\mathrm C(\ell_{1},\ell_{2})$.
\end{Condition}

\noindent Assumption~\ref{as:2a} is $\hyperref[hyp:C]{\mathrm C(\ell,\ell)}$. Condition
$\hyperref[hyp:C]{\mathrm C(\ell_{1},\ell_{2})}$ holds if and only if $V$ preserves inner products,
\begin{equation}
  \big(V\ket{\psi},V\ket{\phi}\big)=\langle\psi\vert\phi\rangle
  \label{eq:hyp-iso}
\end{equation}
for every $\ket{\psi}$  supported on labels of weight at most $\ell_{1}$ and $\ket{\phi}$ supported on labels of weight at most $\ell_{2}$, since both sides expand into the same double sum over $(\vec y_{1},\vec y_{2})$
and differ exactly in the pairs with $\vec y_{1}\ne\vec y_{2}$ and
$P_{\vec y_{1}}\propto P_{\vec y_{2}}$. By the splitting argument that follows
Assumption~\ref{as:2a}, it also holds if and only if
\begin{equation}
  d>\ell_{1}+\ell_{2},
  \label{eq:hyp-distance}
\end{equation}
where $d$ is again the minimal number of Hamiltonian Pauli terms that multiply to the identity.

When $d=\infty$, the vectors $\Symp(P_i)$ are linearly independent over $\mathbb F_2$, so $m\le2n$, $\hyperref[hyp:C]{\mathrm C(\ell_{1},\ell_{2})}$ holds for every $\ell_1,\ell_2$, and $V$ preserves inner products on all of $\mathcal G$. Since $f(H)V=Vf(\hat H)$ for every function $f$, by Eq.~\eqref{eq:gen-Hhat} applied to the polynomial that equals $f$ on the spectra of $H$ and $\hat H$, we have $f(H)=Vf(\hat H)\ket{\vec 0}$. The identities of Sec.~\ref{sec:res-thermo} then hold with $\mathcal{P}_{\ell}$ replaced by any $f$, with no truncation, for example $e^{-\beta H/2}$ at every $\beta$ and $e^{-iHt}$ at every $t$. The decoder of Condition~\ref{hyp:Dec} is then Gaussian elimination on $B^{\mathsf T}$. What remains is Condition~\ref{hyp:H1C} for the vector $f(\hat H)\ket{\vec 0}$.

Each result in Sec.~\ref{sec:results} evaluates one inner product of the form of
Eq.~\eqref{eq:hyp-iso} between the pilot state and the pilot state acted on by the
operator whose value is sought, and $\ell_{1}$ and $\ell_{2}$ are the largest label
weights of the two. The norm of the pilot state compares weight $\ell$ with weight
$\ell$, which is $\hyperref[hyp:C]{\mathrm C(\ell,\ell)}$, the same distance condition as in HDQI. The operator $\hat H^{k}$ raises the weight by at most $k$, so the $k$-th
energy moment needs $\hyperref[hyp:C]{\mathrm C(\ell,\ell+k)}$. A Pauli string that is a known product of
$\kappa$ Hamiltonian terms acts on the pilot state as $X^{\vec\delta_{0}}Z^{S}$
with $|\vec\delta_{0}|=\kappa$ (Eq.~\eqref{eq:res-QPR}), which raises the
weight by at most $\kappa$, so its expectation needs $\hyperref[hyp:C]{\mathrm C(\ell,\ell+\kappa)}$,
and the energy $\hyperref[hyp:C]{\mathrm C(\ell,\ell+1)}$. Two polynomials of degrees $a$ and $b$ give
$\hyperref[hyp:C]{\mathrm C(a,b)}$ for their overlap and $\hyperref[hyp:C]{\mathrm C(a,b+\kappa)}$ for a correlator
between them.

We consider the matrix element $\big(\mathcal{P}_{\ell}(H),Q\mathcal{P}_{\ell}(H)R\big)$ with $Q,R$ Pauli strings. The values above assume that the label $\vec\delta_{0}$ is known, where $QR=\zeta P_{\vec\delta_{0}}$ with $|\zeta|=1$. It sets $\kappa=|\vec\delta_{0}|$ and hence the condition $\mathrm C(\ell,\ell+\kappa)$. When $Q$ and $R$ are given only as Pauli strings, $\vec\delta_{0}$ must first be computed. Expanding $\mathcal{P}_{\ell}(H)$ with Eq.~\eqref{eq:hdqi-expansion} gives
\begin{equation}
  \big(\mathcal{P}_{\ell}(H),Q\mathcal{P}_{\ell}(H)R\big)
  =\sum_{|\vec y_{1}|,|\vec y_{2}|\le\ell}\omega^{*}_{\vec y_{1}}\omega_{\vec y_{2}}
  \big(P_{\vec y_{1}},QP_{\vec y_{2}}R\big).
\end{equation}
Distinct Pauli strings are orthogonal, so a pair contributes only if
$P_{\vec y_{1}}\propto QP_{\vec y_{2}}R$, that is
$B^{\mathsf T}(\vec y_{1}+\vec y_{2})=\Symp(Q)+\Symp(R)$. The right-hand side does
not depend on the pair: the sums $\vec y_{1}+\vec y_{2}$ of all contributing pairs,
vectors of weight at most $2\ell$, share the single syndrome
$\Symp(Q)+\Symp(R)$. An ordinary decoder returns a label $\vec{e} = \vec y_{1}+\vec y_{2}$ from the syndrome $\Symp(Q)+\Symp(R)$. To simplify the classical computation, we assume at most one such label exists, and find the condition that the Hamiltonian must satisfy for this to be true. Let $\vec s=\vec y_{1}+\vec y_{2}$ and $\vec s\,'=\vec y_{1}'+\vec y_{2}'$ be the sums of two contributing pairs. Both have weight at most $2\ell$ and the same syndrome, so $P_{\vec s}\propto P_{\vec s\,'}$. Under $\hyperref[hyp:C]{\mathrm C(2\ell,2\ell)}$, that is $d>4\ell$, this gives $\vec s=\vec s\,'$. Therefore under $d>4\ell$, all contributing pairs have one sum, $\vec\delta_{0}$, and $|\vec\delta_{0}|\le2\ell$. The decoding needs an efficient classical algorithm:
\begin{Condition}[classical decoder]\label{hyp:Dec}
A classical algorithm returns, for every
$\vec g\in\mathbb F_{2}^{2n}$ and in time polynomial in $n$, the label $\vec y$ with
$|\vec y|\le2\ell$ and $B^{\mathsf T}\vec y=\vec g$, or reports that no such label
exists.
\end{Condition}

\noindent Condition \ref{hyp:Dec} differs from Assumption~\ref{as:2b} in three respects. It is called once per
observable, on a single syndrome, and classically. It decodes at weight $2\ell$
instead of $\ell$. And it must report the absence of a solution for every input \cite{berlekamp1968algebraic,massey1969shift,patterson1975algebraic,berlekamp1978inherent},
because a vanishing matrix element is certified by that report and by nothing else. For $d\le4\ell$ several labels can share the syndrome, and App.~\ref{app:list-decoder} replaces Condition~\ref{hyp:Dec} by a list decoder \cite{guruswami1999improved} that returns all of them.

\section{Classically Efficient Computations}
\label{sec:results}

In Sec.~\ref{sec:res-thermo} we present the three duality formulas, Eqs.~(\ref{eq:res-Z})--(\ref{eq:res-moments}), each of which can be evaluated in polynomial time and memory under the conditions and primitive operations of Sec.~\ref{sec:hypotheses}. We then compute each task of Table~\ref{tab:task-method-small} from these formulas and give the cost, the conditions, and the approximation error of each calculation. In Sec.~\ref{sec:res-records} we give a classical algorithm that samples bit strings $x\in\mathbb{F}_2^n$ from the distribution $p(x)=\bra{x}\rho_{\mathcal{P}_{\ell}}\ket{x}$ at a cost of $O(nN)$ operations, where $N$ is the number of ordered products $P_{\vec{\delta}}$ of Hamiltonian terms that are diagonal; the algorithm runs in polynomial time when $N$ is polynomial in $m$. 

Throughout, $\langle A\rangle_{\mathcal{P}_{\ell}}$ denotes the expectation value of an operator $A$ in $\rho_{\mathcal{P}_{\ell}}$,
\begin{equation}
  \langle A\rangle_{\mathcal{P}_{\ell}}=\frac{\mathrm{Tr}\,[\mathcal{P}_{\ell}(H)^{\dagger}A\,\mathcal{P}_{\ell}(H)]}{\mathrm{Tr}\,[\mathcal{P}_{\ell}(H)^{\dagger}\mathcal{P}_{\ell}(H)]}.
\end{equation}

\subsection{Efficient computation of expectation values}
\label{sec:res-thermo}

Let $Q$ and $R$ be Pauli strings and $\vec\delta_{0}$ a decomposition of the pair,
a label with $QR=\zeta P_{\vec\delta_{0}}$ and $|\zeta|=1$. Put
$r_{j}:=\lambda(R,P_{j})$ and let $S$ be the support of $\vec r+\vec t(\vec\delta_{0})$,
with $\vec t(\vec\delta_{0})$ the indicator vector of $T(\vec\delta_{0})$. Moving
$R$ to the left through each ordered product and applying Eq.~\eqref{eq:gen-lift}
gives, for every $H$,
\begin{equation}
  Q\,\mathcal{P}_{\ell}(H)\,R=\zeta\,V\,X^{\vec\delta_{0}}Z^{S}\,\mathcal{P}_{\ell}(\hat H)\ket{\vec 0} .
  \label{eq:res-QPR}
\end{equation}
The right-hand side is $V$ applied to a vector supported on labels of weight at most
$\ell+\kappa$, $\kappa:=|\vec\delta_{0}|$, so Eq.~\eqref{eq:hyp-iso} gives, under
$\hyperref[hyp:C]{\mathrm C(\ell,\ell+\kappa)}$,
\begin{equation}
  \frac{\mathrm{Tr}\big[\mathcal{P}_{\ell}(H)^{\dagger}\,Q\,\mathcal{P}_{\ell}(H)\,R\big]}{2^{n}\mathcal N^{2}}
  =\zeta\,\bra{\omega}X^{\vec\delta_{0}}Z^{S}\ket{\omega},
  \label{eq:res-pullback}
\end{equation}
that is, a Pauli expectation value in the normalized pilot state on $m$ qubits. The identity holds
under $\hyperref[hyp:C]{\mathrm C(\ell,\ell+\kappa)}$, takes one call to (O2) and no decoder, and moves by at most
$2\eta$ under Condition~\ref{hyp:H1Ceta}. When no decomposition is known,
Condition~\ref{hyp:Dec} returns it in one call, and Eq.~\eqref{eq:res-pullback} holds under $\hyperref[hyp:C]{\mathrm C(2\ell,2\ell)}$. If Condition \ref{hyp:Dec} reports
that no label of weight at most $2\ell$ exists, the left-hand side vanishes.

Three identities follow from Eqs.~\eqref{eq:hyp-iso}, \eqref{eq:gen-Hhat}
and~\eqref{eq:res-pullback}. They are exact, and each holds under the code condition
stated with it:
\begin{align}
  \mathrm{Tr}\,[\mathcal{P}_{\ell}(H)^\dagger\mathcal{P}_{\ell}(H)]&=2^{n}\mathcal N^{2}
  &&\hyperref[hyp:C]{\mathrm C(\ell,\ell)},
  \label{eq:res-Z}\\
  \langle Q\rangle_{\mathcal{P}_{\ell}}&=\zeta\bra{\omega}X^{\vec\delta_{0}}Z^{S}\ket{\omega}
  &&\hyperref[hyp:C]{\mathrm C(\ell,\ell+\kappa)},
  \label{eq:res-Q}\\
  \langle H^{k}\rangle_{\mathcal{P}_{\ell}}&=\bra{\omega}\hat H^{k}\ket{\omega}
  &&\hyperref[hyp:C]{\mathrm C(\ell,\ell+k)},
  \label{eq:res-moments}
\end{align}
with $\vec\delta_{0}$ and $S$ those of Eq.~\eqref{eq:res-QPR} for the pair
$(I,Q)$. The partition function of Eq.~\eqref{eq:res-Z} holds under exactly
Assumption~\ref{as:2a}, the condition under which HDQI prepares its state, takes one call
to (O1), and moves by a relative $2\eta+\eta^{2}$ under Condition~\ref{hyp:H1Ceta}. HDQI carries
this identity as the normalization of its output. A Pauli expectation value,
Eq.~\eqref{eq:res-Q}, holds under $\hyperref[hyp:C]{\mathrm C(\ell,\ell+\kappa)}$, takes one call to (O2), and
moves by at most $2\eta$ under Condition~\ref{hyp:H1Ceta}. The energy is a sum of terms with
$\kappa=1$, and its condition $\hyperref[hyp:C]{\mathrm C(\ell,\ell+1)}$, that is $d>2\ell+1$, is the
condition of HDQI's semicircle theorem~\cite{schmidhuber2025hamiltonian}. It
takes $m$ calls to (O2) and moves by at most $2\eta\sum_{i}|c_{i}|$ under
Condition~\ref{hyp:H1Ceta}. The $k$-th moment holds under $\hyperref[hyp:C]{\mathrm C(\ell,\ell+k)}$, takes at most
$m^{k}$ calls to (O2), since $\hat H^{k}$ is a sum of at most $m^{k}$ Pauli strings, or
$k$ calls to (O4) with access to degree $\ell+k$, and moves by at most $2\eta K^{k}$ under
Condition~\ref{hyp:H1Ceta}, with $K\ge\lVert\hat H\rVert$.

For two coupling vectors $\mathbf c$ and $\mathbf c'$ on the same strings, with normalized pilot states $\ket{\omega}$ and $\ket{\omega'}$ of degrees $\ell$ and $\ell'$, the normalized overlap of $\mathcal{P}_{\ell}(H_{\mathbf c})$ and $\mathcal{P}_{\ell}'(H_{\mathbf c'})$ is $\langle\omega\vert\omega'\rangle$ under $\hyperref[hyp:C]{\mathrm C(\ell,\ell)}$ and $\hyperref[hyp:C]{\mathrm C(\ell',\ell')}$, takes one call to (O3) and two to (O1), and moves by at most $2(\eta+\eta')$ under approximate access, with $\eta'$ the relative error of $\ket{\omega'}$.

Using Eqs.~\eqref{eq:res-Z} and~\eqref{eq:res-Q} gives a way to compute the reduced density matrix of a set $A$ of qubits:
\begin{equation}
  \mathrm{Tr}_{\bar A}\,\rho_{\mathcal{P}_{\ell}}
  =2^{-|A|}\sum_{Q\ \mathrm{on}\ A}\langle Q\rangle_{\mathcal{P}_{\ell}}\,Q ,
  \label{eq:res-rdm}
\end{equation}
where $\bar A$ is the complement of $A$ and the sum runs over the $4^{|A|}$ Pauli
strings supported on $A$, polynomially many for $|A|=O(\log n)$. A Pauli string on $A$
is in general not a known product of Hamiltonian terms, so each
$\langle Q\rangle_{\mathcal{P}_{\ell}}$ in Eq.~\eqref{eq:res-Q} needs its own label
$\vec\delta_{0}$, which Condition \ref{hyp:Dec} computes from the
syndrome $\Symp(Q)$ under $\hyperref[hyp:C]{\mathrm C(2\ell,2\ell)}$. When no product
of at most $2\ell$ Hamiltonian terms is proportional to $Q$, the decoder reports that
no label exists, so $\langle Q\rangle_{\mathcal{P}_{\ell}}=0$. The reduced density matrix
holds under $\hyperref[hyp:C]{\mathrm C(2\ell,2\ell)}$, takes $4^{|A|}$ decoder calls and at most $4^{|A|}$ calls to
(O2), and, evaluated on the projected vector under Condition~\ref{hyp:H1Ceta}, is the reduced state of
$\sigma$, within trace distance $\eta$ of that of $\rho_{\mathcal{P}_{\ell}}$.

Thermal states require polynomials that approximate an exponential. The Chebyshev truncation of $e^{-bx}$ on $[-K,K]$, $b>0$, has relative error at most $\delta$ whenever its degree satisfies~\cite{schmidhuber2025hamiltonian}
\begin{equation}
  \ell\ge2.24\,bK+0.648\ln(2/\delta) .
  \label{eq:res-degree}
\end{equation}
The first term grows with the rate $b$, and the second is set by the accuracy alone.
For a symmetric split, let $\mathcal{P}_{\ell}$ be the degree-$\ell$ Chebyshev truncation of
$e^{-\beta x/2}$ on $[-K,K]$, with $K\ge\lVert H\rVert$ certified, for instance
$K=\sum_{i}|c_{i}|$. A degree
$\ell\ge1.12\beta K+0.648\ln(12/\varepsilon)$, Eq.~\eqref{eq:res-degree} at $b=\beta/2$ and $\delta=\varepsilon/6$, gives
$\tfrac12\lVert\rho_{\mathcal{P}_{\ell}}-e^{-\beta H}/Z_{\beta}\rVert_{1}\le\varepsilon$~\cite{schmidhuber2025hamiltonian} with $Z_\beta$ the partition function,
and Eqs.~\eqref{eq:res-Z}--\eqref{eq:res-moments} then return $Z_{\beta}$ to relative error $\varepsilon/2$, the free energy to
$\varepsilon/\beta$, a thermal Pauli expectation to $2\varepsilon$, and the
$k$-th energy moment to $2\varepsilon K^{k}$. For finite $d$, the code caps the degree, and with it
the inverse temperature. A condition $\hyperref[hyp:C]{\mathrm C(\ell,\ell+c)}$, that is $d>2\ell+c$, admits every $\beta$
with
\begin{equation}
  2.24\,\beta K+1.3\ln(12/\varepsilon)\le d-2-c ,
  \label{eq:res-reach}
\end{equation}
so at large $d$ every fixed surplus $c$ reaches $\beta\approx d/(2.24K)$, the
reach of HDQI itself, and $\hyperref[hyp:C]{\mathrm C(2\ell,2\ell)}$ reaches half of it, see Fig.~\ref{fig:frontier}.

The thermal results above, like HDQI, use the symmetric split $e^{-\beta H}=e^{-\beta H/2}e^{-\beta H/2}$. A classical computation can split $e^{-\beta H}$ unequally: by cyclicity of the trace, $\mathrm{Tr}(e^{-\beta H}Q)=\mathrm{Tr}(e^{-\beta_LH}Qe^{-\beta_RH})$ for every $\beta_L+\beta_R=\beta$. Let $p_L$ and $p_R$ be polynomials of degrees $\ell_L$ and $\ell_R$ that approximate $e^{-\beta_Lx}$ and $e^{-\beta_Rx}$, and let $\mathcal N_L\ket{\omega_L}:=p_L(\hat H)\ket{\vec 0}$ and $\mathcal N_R\ket{\omega_R}:=p_R(\hat H)\ket{\vec 0}$ be their pilot states. With $\vec\delta_0$ and $S=T(\vec\delta_0)$ those of Eq.~\eqref{eq:res-QPR} for the pair $(Q,I)$, Eq.~\eqref{eq:hyp-iso} gives
\begin{equation}
  \frac{\mathrm{Tr}[p_L(H)Q\,p_R(H)]}{\mathrm{Tr}[p_L(H)p_R(H)]}
  =\zeta\,\frac{\bra{\omega_L}X^{\vec\delta_0}Z^{S}\ket{\omega_R}}{\langle\omega_L\vert\omega_R\rangle}
  \quad\hyperref[hyp:C]{\mathrm C(\ell_L,\ell_R+\kappa)} .
  \label{eq:res-split}
\end{equation}
At $\beta_L=0$, $p_L=1$ and $\ket{\omega_L}=\ket{\vec 0}$, so a single pilot state suffices, that of a polynomial $q$ of degree $\ell'$ for $e^{-\beta x}$. Equation~\eqref{eq:res-split} then gives $\langle Q\rangle_\beta\approx\pm\zeta\,\omega_{\vec\delta_0}/\omega_{\vec 0}$, a ratio of two amplitudes of that pilot state with the sign of $Z^{S}$ on $\ket{\vec\delta_0}$, under $\hyperref[hyp:C]{\mathrm C(0,\ell'+\kappa)}$, that is $d>\ell'+\kappa$.
The split moves the code condition and the access error in opposite directions. The smallest $\ell'$ allowed by Eq.~\eqref{eq:res-degree} at $b=\beta$ and $\delta=\varepsilon/6$ satisfies $\ell'\le2.24\beta K+0.648\ln(12/\varepsilon)+1$ and puts $q(H)/\mathrm{Tr}\,q(H)$ within trace distance $\varepsilon$ of the Gibbs state~\cite{schmidhuber2025hamiltonian}, and $\hyperref[hyp:C]{\mathrm C(0,\ell'+c)}$, that is $d>\ell'+c$, admits every $\beta$ with
\begin{equation}
  2.24\,\beta K+0.65\ln(12/\varepsilon)\le d-1-c .
  \label{eq:res-reach-asym}
\end{equation}
Compared with Eq.~\eqref{eq:res-reach}, the accuracy term enters once instead of twice, so at fixed $d$ and $\varepsilon$ the inverse temperature increases.  Under approximate access  (Condition~\ref{hyp:H1Ceta}), the access error of Eq.~\eqref{eq:res-split} is divided by $\langle\omega_L\vert\omega_R\rangle\approx Z_\beta/\sqrt{Z_{2\beta_L}Z_{2\beta_R}}$. This overlap equals one only at $\beta_L=\beta_R$, where Eq.~\eqref{eq:res-stability} bounds the error by $2\eta$. At $\beta_L=0$ it is $\langle\vec 0\vert\omega\rangle\approx e^{-(n\ln2-S_2)/2}$, with $S_2$ the R\'enyi-2 entropy of $e^{-\beta H}/Z_\beta$, which is exponentially small in $n$ at fixed $\beta>0$ (see App.~\ref{app:split}). The asymmetric split is therefore preferable when the pilot state is held exactly, Condition~\ref{hyp:H1C}, or with $\eta\ll\langle\vec 0\vert\omega\rangle$.

The generalized correlator~\cite{foini2019eth,parker2019universal}
\begin{align}\label{eq:res-corr}
  G_{\beta,\tau}(t)&=\frac{\mathrm{Tr}\big[e^{-(\beta-\tau)H}Q(t)\,e^{-\tau H}R\big]}{Z_{\beta}} \\
  Q(t)&=e^{iHt}Qe^{-iHt}, \nonumber
\end{align}
with $0\le\tau\le\beta$ and $Q,R$ Pauli strings, interpolates between the two common thermal correlators. The standard correlator of linear response is the average of the endpoints,
$\tfrac12\big[G_{\beta,0}(t)+G_{\beta,\beta}(t)\big]=\tfrac12\langle\{Q(t),R\}\rangle_{\beta}$, and the Wightman correlator is the midpoint, $G_{\beta,\beta/2}(t)$. Both correlators need only the pilot state of $e^{-\beta H/2}$, that is, the symmetric split; other values of $\tau$ amplify the access error, as shown at the end of this subsection. Let $G_\beta$ be a polynomial
of degree $\ell_\beta$ that approximates $e^{-\beta x/2}$ on $[-K,K]$, and let
$\mathcal N\ket{\omega}:=G_\beta(\hat H)\ket{\vec 0}$, so that $Z_\beta=2^n\mathcal N^2$ by
Eq.~\eqref{eq:res-Z}. Since $Q(t)$ and $R$ are Hermitian,
$G_{\beta,\beta}(t)=\mathrm{Tr}[Q(t)e^{-\beta H}R]/Z_\beta
=\mathrm{Tr}[e^{-\beta H}(Q(t)R)^{\dagger}]/Z_\beta=G_{\beta,0}(t)^{*}$, so
$\tfrac12[G_{\beta,0}+G_{\beta,\beta}](t)=\mathrm{Re}\,G_{\beta,0}(t)$. By cyclicity of the trace, the numerators for the standard and Wightman correlators are inner products of
operators,
\begin{align*}
  \mathrm{Tr}\big[e^{-\beta H}Q(t)R\big]
  &=2^n\big(e^{-\beta H/2},\,Q(t)R\,e^{-\beta H/2}\big),\\
  \mathrm{Tr}\big[e^{-\beta H/2}Q(t)e^{-\beta H/2}R\big]
  &=2^n\big(e^{-\beta H/2},\,Q(t)\,e^{-\beta H/2}R\big),
\end{align*}
and $G_{\beta,\beta}(t)=G_{\beta,0}(t)^{*}$, so the standard correlator is
$\mathrm{Re}\,G_{\beta,0}(t)$. Write $Q=\zeta_q P_{\vec\delta_q}$ and $R=\zeta_r P_{\vec\delta_r}$
with $|\zeta_q|=|\zeta_r|=1$. Multiplication from the left by $Q$ or $R$ lifts by
Eq.~\eqref{eq:gen-lift}, multiplication from the right by $R$ lifts by Eq.~\eqref{eq:res-QPR},
and $e^{\pm iHt}V=Ve^{\pm i\hat Ht}$ by Eq.~\eqref{eq:gen-Hhat}. Hence
\begin{align}
  \tfrac12\big[G_{\beta,0}+G_{\beta,\beta}\big](t)&=\mathrm{Re}\,C_t(S_r),
  \label{eq:res-corr-std}\\
  G_{\beta,\beta/2}(t)&=C_t(S'_r),
  \label{eq:res-corr-W}
\end{align}
where
\begin{equation}
  C_t(S):=\zeta_q\zeta_r\bra{\omega}e^{i\hat Ht}X^{\vec\delta_q}Z^{S_q}
  e^{-i\hat Ht}X^{\vec\delta_r}Z^{S}\ket{\omega},\label{eq:res-corr-Ct}
\end{equation}
$S_q=T(\vec\delta_q)$, $S_r=T(\vec\delta_r)$, and $S'_r$ is the support of
$\vec r+\vec t(\vec\delta_r)$ with $r_j=\lambda(R,P_j)$, as in Eq.~\eqref{eq:res-QPR}. These identities hold only where $V$ preserves inner products, and $e^{-i\hat Ht}$ spreads
$\ket{\omega}$ over labels of every weight. For finite $d$ we therefore replace $e^{-ixt}$ by a polynomial of degree $\ell_t$ with $\sup_{[-K,K]}|c_t(x)-e^{-ixt}|\le\epsilon$; its Chebyshev (Jacobi--Anger) truncation has $\ell_t=O(Kt+\log(1/\epsilon))$~\cite{low2019hamiltonian,gilyen2019quantum}. This way, the two vectors in Eqs.~\eqref{eq:res-corr-std} and~\eqref{eq:res-corr-W} have
label weights at most $\ell_\beta+\ell_t+\kappa_Q$ and $\ell_\beta+\ell_t+\kappa_R$, so both
correlators hold under $\hyperref[hyp:C]{\mathrm C(\ell_\beta+\ell_t+\kappa_Q,\,
\ell_\beta+\ell_t+\kappa_R)}$, that is
\begin{equation}
  d>2\ell_\beta+2\ell_t+\kappa_Q+\kappa_R .
  \label{eq:res-corr-code}
\end{equation}
Each correlator then takes $2\ell_t$ calls to (O4), $\ell_t$ to build each of the polynomial approximations of $e^{-i\hat Ht}\ket{\omega}$ and $e^{-i\hat Ht}X^{\vec\delta_r}Z^{S}\ket{\omega}$, one call to (O3)
for the matrix element of $X^{\vec\delta_q}Z^{S_q}$ between them, and one call to (O1) for
$\mathcal N$.
For finite $d$, the code condition caps the time: with $\ell_t\approx Kt$,
only $t\lesssim(d-2\ell_\beta-\kappa_Q-\kappa_R)/(2K)$ is reached. A quantum computer reaches
every $t$: HDQI prepares the purification at $G_\beta\approx e^{-\beta x/2}$, independent of
$t$, and $e^{-iHt}$ is applied afterwards by Hamiltonian
simulation~\cite{low2017optimal}.

The error is bounded independently of $n$ and $t$. Take $K=\sum_i|c_i|$, so the spectra of
both $H$ and $\hat H$ lie in $[-K,K]$. The operator between
$\bra{\omega}$ and $\ket{\omega}$ in Eq.~\eqref{eq:res-corr-Ct} is unitary, and Eq.~\eqref{eq:res-stability} bounds the change caused by approximate access by $2\eta$.
Replacing each time evolution by the approximating polynomial changes this operator by at most $2\epsilon+\epsilon^2$ in norm, so the total error is $2\eta+2\epsilon+O(\eta\epsilon,\epsilon^2)$.
For $\tau\notin\{0,\beta/2,\beta\}$ this no longer holds. A single pilot state of $e^{-\beta H/2}$ leaves imaginary-time evolution in the evaluated operator, and Eq.~\eqref{eq:res-stability} then bounds the error by $2\eta$ times its norm, which in general grows with $n$. Two pilot states, of $e^{-(\beta-\tau)H}$ and $e^{-\tau H}$, keep the operator unitary but introduce the normalization factor $\sqrt{Z_{2\beta-2\tau}Z_{2\tau}}/Z_\beta$, which grows exponentially with $n$. This factor is the inverse of the overlap in Eq.~\eqref{eq:res-split} at $\beta_L=\beta-\tau$, $\beta_R=\tau$; App.~\ref{app:split} derives this overlap.

\subsection{Efficient bit-string sampling}
\label{sec:res-records}

Sampling bit strings $x\in\mathbb F_{2}^{n}$ from the distribution defined by $p(x)=\bra{x} \rho_{\mathcal{P}_{\ell}} \ket{x}$ is hard in general, since there is an exponential number of possible bit strings. Here we give an algorithm whose complexity depends on properties of the Hamiltonian alone and is not always exponential, see App.~\ref{app:FA} for such a local Hamiltonian. To do that, we sample one bit at a time, building on the chain rule
\begin{equation}
p(x)=\Pr[x_1]\cdot\Pr[x_2|x_1]\cdot\Pr[x_3|x_1x_2]\cdots\Pr[x_n|x_1\dots x_{n-1}] \label{eq:chain_rule}
\end{equation}
Since
$\ket{x}\!\bra{x}=2^{-n}\sum_{v}(-1)^{v\cdot x}Z^{v}$,
\begin{equation}
  p(x)=\sum_{v\in\mathbb F_{2}^{n}}(-1)^{v\cdot x}\,\hat p(v),\qquad
  \hat p(v):=2^{-n}\langle Z^{v}\rangle_{\mathcal{P}_{\ell}},
  \label{eq:res-fourier}
\end{equation}
so $p(x)$ is determined by its Fourier coefficients $\hat p(v)$.

Most coefficients vanish. By the argument of Sec.~\ref{sec:hyp-code} with $Q=Z^{v}$
and $R=I$, a pair $(\vec y_{1},\vec y_{2})$ contributes to
$\langle Z^{v}\rangle_{\mathcal{P}_{\ell}}$ only if
$B^{\mathsf T}(\vec y_{1}+\vec y_{2})=\Symp(Z^{v})=(\vec 0,v)^{\mathsf T}$. With
$B_{X}^{\mathsf T}$ the upper half of $B^{\mathsf T}$, whose $i$-th column is the $X$
part of $P_{i}$, a label $\vec\delta=\vec y_{1}+\vec y_{2}$ that contributes has weight at most $2\ell$
and lies in
\begin{equation}
  \mathcal C_{X}:=\big\{\vec\delta\in\mathbb F_{2}^{m}:\ B_{X}^{\mathsf T}\vec\delta=0\big\},
  \label{eq:res-CX}
\end{equation}
the labels whose ordered product $P_{\vec\delta}$ has no $X$ part and is proportional to
a single string $Z^{v}$. Let $N$ denote the number of elements of $\mathcal C_{X}$ of
weight at most $2\ell$, the empty label included, so at most $N$ coefficients $\hat p(v)$ are nonzero. Additionally, let $w_{X}:=\max\{|\vec\delta|:\ \vec\delta\in\mathcal C_{X},\ |\vec\delta|\le2\ell\}\le2\ell$ be the largest weight of a listed label.

\begin{figure*}[t]
\includegraphics[width=0.85\textwidth]{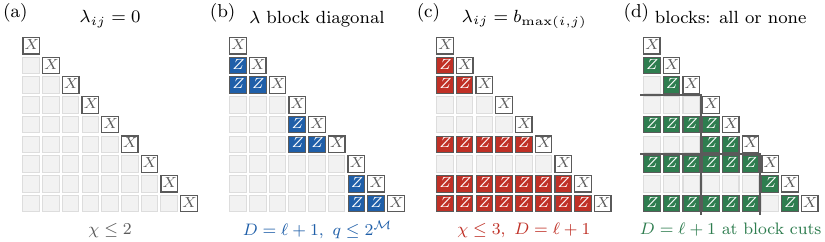}
\caption{\label{fig:strings}%
\textbf{The strings of $\hat H$ in four regimes.} Row $i$ of each triangle is the term
$c_{i}X_{i}Z^{T_{i}}$ of Eq.~\eqref{eq:gen-Hhat}: an $X$ on the diagonal and a $Z$ at
each earlier site $j$ with $\lambda_{ij}=1$. (a)~Commuting $H$: no strings, and $\hat H$
is a matrix product operator of bond dimension $\chi\le2$. (b)~Small connected components
of the anticommutation graph: every string stays inside its component, and the pilot state has
bond dimension $D=\ell+1$ on blocks of local dimension $q\le2^{\mathcal M}$, with
$\mathcal M$ the size of the largest component. (c)~Predecessor-uniform ordering:
$\lambda_{ij}$ depends only on $\max(i,j)$, every string is a prefix, $\chi\le3$ and
$D=\ell+1$. (d)~Blocks of consecutive terms (gray lines): any strings inside a block, and
each term anticommutes with all terms of all earlier blocks or with none of them. The pilot
state has $D=\ell+1$ at every block boundary.}
\end{figure*}

To use Eq.~\eqref{eq:chain_rule} for the bit $x_j$ (starting at $j=1$ up to $j=n$) is to sample from $\Pr[x_j | x_1 \dots x_{j-1}]$. That is a coin flip with bias 
\begin{equation}
  q_{j}:=\Pr\big[x_{j}=0\mid x_{1}\cdots x_{j-1}\big]
  =\frac{\Pr\big[x_{1}\cdots x_{j-1}0\big]}{\Pr\big[x_{1}\cdots x_{j-1}\big]} .
  \label{eq:res-bias}
\end{equation}
The probability to sample a prefix $x_1\dots x_{j}$ is obtained from Eq.~\eqref{eq:res-fourier} by summing out all suffix bits $x_{j+1} \dots x_n$:
\begin{equation}
  \Pr\big[x_{1}\cdots x_{j}=a\big]
  =2^{\,n-j}\!\!\sum_{v:\ \mathrm{supp}\,v\subseteq\{1,\dots,j\}}\!\!
  \hat p(v)\,(-1)^{v\cdot(a,\vec 0)}.
  \label{eq:res-marginal}
\end{equation}

Given the list of the $N$ labels, the sampler reads:
\begin{enumerate}
\item For each listed $\vec\delta$, with $Z^{v}\propto P_{\vec\delta}$, evaluate
  $\hat p(v)$ by Eq.~\eqref{eq:res-Q}. Set
  $s_{v}=1$ and $\Pi_{0}=1$.
\item For $j=1,\dots,n$: compute $\Pi^{(0)}=2^{\,n-j}\sum_{v}\hat p(v)\,s_{v}$ over the
  $v$ with $\mathrm{supp}\,v\subseteq\{1,\dots,j\}$ as in Eq.~\eqref{eq:res-marginal}; draw $x_{j}=0$ with probability
  $q_{j}=\Pi^{(0)}/\Pi_{j-1}$ as in Eq.~\eqref{eq:res-bias} and $x_{j}=1$ otherwise; set $\Pi_{j}=\Pi^{(0)}$ if
  $x_{j}=0$ and $\Pi_{j}=\Pi_{j-1}(1-q_{j})$ if $x_{j}=1$; if $x_{j}=1$, reverse the
  sign $s_{v}$ of every $v$ with $v_{j}=1$, since the phase now includes a $(-1)^{v_j x_j}=-1$ factor.
\item Return $x=(x_{1},\dots,x_{n})$.
\end{enumerate}

The $N$ signs $s_{v}=(-1)^{v\cdot(x_{1},\dots,x_{j},\vec 0)}$ carry the prefix. Each step costs $O(N)$ operations, a sample costs $O(nN)$, and the output has probability $\prod_{j}\Pi_{j}/\Pi_{j-1}=p(x)$. Step~1 evaluates Eq.~\eqref{eq:res-Q} with a known label of weight $w(v)$, which holds under $\hyperref[hyp:C]{\mathrm C(\ell,\ell+w(v))}$. The sampler therefore holds under $\hyperref[hyp:C]{\mathrm C(\ell,\ell+w_{X})}$, that is $d>2\ell+w_{X}$, which is never stronger than $\hyperref[hyp:C]{\mathrm C(2\ell,2\ell)}$ since $w_{X}\le2\ell$. No decoder is needed, because each $v$ is read off from a listed label. When every diagonal product of terms has weight at most a number $w_{\max}$ that does not depend on $\ell$, $w_{X}\le w_{\max}$ is a fixed surplus in Eq.~\eqref{eq:res-reach}, and at large $d$ the sampler reaches $\beta\approx d/(2.24K)$, as HDQI does. 

The total cost has three parts. The first is the list of labels. $\mathcal C_{X}$ is the kernel over $\mathbb F_{2}$ of the $n\times m$ matrix $B_{X}^{\mathsf T}$, and Gaussian elimination gives a basis of it in $O(nm\min(n,m))$ operations. Its dimension is $k_{X}:=m-\operatorname{rank}B_{X}^{\mathsf T}$. The $N$ labels and their $v$ are listed in $O(2^{k_{X}}(m+n))$ operations, which is polynomial when $k_{X}=O(\log m)$. The second part is the coefficients: $N$ calls to (O2), which cost $O(NmD^{3})$ operations for a pilot state held as a matrix product state of bond dimension $D$ (Sec.~\ref{sec:hyp-access}), once the pilot state is built. The third is $O(nN)$ operations per sample. Drawing $s$ samples therefore costs the
listing, plus $O(NmD^{3}+snN)$ operations.

Under Condition~\ref{hyp:H1Ceta} we run the sampler on the projected vector
$\psi=\Pi_{\ell}\tilde w$ of Sec.~\ref{sec:hyp-access}. Evaluated on $\psi$, the coefficients
are exactly those of $p_{\sigma}(x):=\bra{x}\sigma\ket{x}$, a probability distribution.
Every $\Pi^{(0)}$ is then a marginal of $p_{\sigma}$, every bias $q_{j}$ lies in $[0,1]$, and
the output is an exact sample of $p_{\sigma}$, within total variation distance $\eta$ of $p$,
since a measurement does not increase the trace distance.

\section{New class of Hamiltonians with MPS pilot states}
\label{sec:classes}
\begin{figure}[t]
\includegraphics[width=\columnwidth]{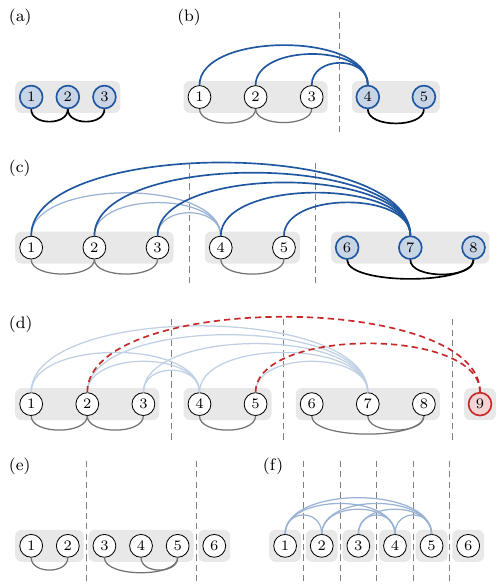}
\caption{\label{fig:blocks}%
\textbf{The block class, built one block at a time.} Anticommutation graph of a
Hamiltonian in the block class. Vertices are the terms $P_{i}$ in their ordering, gray
boxes are the blocks, arcs below the line join terms of the same block, and arcs above
the line join a term to terms of earlier blocks. Newly added terms are shaded. Dashed
vertical lines are the block boundaries, at which every later term anticommutes with
all earlier terms or with none; at these boundaries the pilot state has Schmidt rank at
most $\ell+1$. Top row: the graph inside block~1 is arbitrary; in block~2, $P_{4}$
anticommutes with all terms of block~1 and $P_{5}$ with none. Middle row: in block~3,
$P_{7}$ anticommutes with all terms of blocks~1 and~2, and $P_{6}$ and $P_{8}$ with
none; a term $P_{9}$ that anticommutes with only $P_{2}$ and $P_{5}$ violates the
condition. Bottom row: blocks equal to the connected components, with no arcs between
blocks, give the small-component class, and blocks of one term give the
predecessor-uniform class.}
\end{figure}

HDQI and the classical algorithm both need the pilot state: HDQI through a polynomial circuit that prepares it, Assumption~\ref{as:1}, and the classical algorithm through a description that supports the operations of Condition~\ref{hyp:H1C}. A matrix product state (MPS) of polynomial bond dimension provides both (Sec.~\ref{sec:hyp-access}). In this section we use the duality of Sec.~\ref{sec:duality} to find a class of Hamiltonians whose pilot state is an MPS. Two classes of Hamiltonians are known to satisfy
Assumption~\ref{as:1}~\cite{schmidhuber2025hamiltonian,wocjan2026factorization}, and
both have a matrix-product pilot state. Our class contains both, and so enlarges the set
of Hamiltonians that satisfy HDQI's Assumption~\ref{as:1}.

A pilot state is a matrix product state of bond dimension $D$ exactly when the Schmidt rank of
$\mathcal{P}_{\ell}(\hat H)\ket{\vec 0}$ is at most $D$ at every cut, for every polynomial $\mathcal{P}_{\ell}$ of degree at most $\ell$. Under that bound, $\ell$ rounds of applying the matrix product operator of $\hat H$, of bond dimension $\chi$, each followed by an exact  compression, return the pilot state in $O\big(\ell m(D\chi)^{3}\big)$ operations.

The two classes known previously are Hamiltonians with sparse anticommutation graphs ~\cite{schmidhuber2025hamiltonian,bu2026hamiltonian} and predecessor-uniform (PU) Hamiltonians ~\cite{wocjan2026factorization}. The anticommutation graph of $H$ is defined to have one vertex per term and an edge for each
anticommuting pair. If the connected components of this graph
have at most $\mathcal M$ vertices, $\hat H$ splits into commuting blocks, and the pilot state has bond dimension $\ell+1$
on blocks of local dimension at most
$2^{\mathcal M}$ \cite{schmidhuber2025hamiltonian}. If the terms
admit a PU ordering, in which each term commutes with all of its
predecessors or anticommutes with all of them, the bond dimension is
$\ell+1$ \cite{wocjan2026factorization}. In this section we show that both classes satisfy the same condition, which is displayed in Fig.~\ref{fig:strings} directly.

Sufficient conditions for bond dimension at most $\ell+1$ can be read off from the
strings $Z^{T_{i}}$ of Eq.~\eqref{eq:gen-Hhat}. Row $i$ of each panel in Fig.~\ref{fig:strings}
represents the source term $X_{i}Z^{T_{i}}$, with $X$ in column $i$ and $Z$ in each
column $j<i$ for which $P_{i}$ anticommutes with $P_{j}$. Draw a vertical line between
columns $p$ and $p+1$. The condition is that every row below row $p$ is either all $Z$
or empty left of the line, that is, every term $P_{i}$ with $i>p$ anticommutes with all
of $P_{1},\dots,P_{p}$ or with none of them. Under this condition, the Schmidt rank of
$\mathcal{P}_{\ell}(\hat H)\ket{\vec 0}$ across the line is at most $\min(\ell+1,2^{p})$ for
every polynomial $\mathcal{P}_{\ell}$ of degree at most $\ell$.

To see why, split $\hat H$ by drawing lines between columns and rows $p$ and $p+1$. The rows above the line act only on qubits
$1,\dots,p$, and their sum is $\hat H_{\le p}=\sum_{i=1}^{p}c_{i}X_{i}Z^{T_{i}}$. Left of
the line, each row below it carries either the identity or $S=Z_{1}\cdots Z_{p}$, so
\begin{equation}
  \hat H=\hat H_{\le p}\otimes I+I\otimes B_{0}+S\otimes B_{1},
  \label{eq:res-cut-split}
\end{equation}
where $B_{0}$ collects the rows that are empty left of the line and $B_{1}$ the rows
that are all $Z$ there, each restricted to the qubits right of the line. Each term of
$\hat H_{\le p}$ has a single $X$, on a qubit left of the line, tensored with only $Z$
operators, so $S$ anticommutes with it. Moving $S$ through $\mu$ factors of
$\hat H_{\le p}$ therefore gives $S\hat H_{\le p}^{\mu}=(-1)^{\mu}\hat H_{\le p}^{\mu}S$,
and $S$ leaves $\ket{\vec 0_{\le p}}$ invariant. With
$\hat H_{>p}^{(\mu)}:=B_{0}+(-1)^{\mu}B_{1}$, applying $\hat H$ to a vector
$\hat H_{\le p}^{\mu}\ket{\vec 0_{\le p}}\otimes\ket{R}$ gives
\begin{equation}
  \hat H_{\le p}^{\mu+1}\ket{\vec 0_{\le p}}\otimes\ket{R}
  +\hat H_{\le p}^{\mu}\ket{\vec 0_{\le p}}\otimes\hat H_{>p}^{(\mu)}\ket{R}.
  \label{eq:res-cut-step}
\end{equation}
The operator $S$ creates no new vector left of the line; it contributes only the sign
$(-1)^{\mu}$, set by the number $\mu$ of terms of $\hat H_{\le p}$ applied so far. By
induction on $k$, the vector $\hat H^{k}\ket{\vec 0}$ keeps this form,
\begin{align}
  \hat H^{k}\ket{\vec 0}&=\sum_{\mu=0}^{k}\hat H_{\le p}^{\mu}\ket{\vec 0_{\le p}}\otimes\ket{R_{k,\mu}},
  \label{eq:res-cut-form}\\
  \ket{R_{k+1,\mu}}&=\ket{R_{k,\mu-1}}+\hat H_{>p}^{(\mu)}\ket{R_{k,\mu}},
  \label{eq:res-cut-rec}
\end{align}
with $\ket{R_{0,0}}=\ket{\vec 0_{>p}}$ and $\ket{R_{k,-1}}=0$. For a polynomial
$\mathcal{P}_{\ell}$ of degree at most $\ell$, the vector $\mathcal{P}_{\ell}(\hat H)\ket{\vec 0}$ is then
a sum of at most $\ell+1$ products across the line, since, with $\ket{L_\mu}=\hat H_{\le p}^{\mu}|0_{\leq p}\rangle$,
\begin{equation}
    \sum_{k=0}^{\ell}a_k\sum_{\mu=0}^{k}\ket{L_\mu}\otimes \ket{R_{k,\mu}}=\sum_{\mu=0}^{\ell}\ket{L_\mu}\otimes\Big(\sum_{k=\mu}^{\ell}a_k\,\ket{R_{k,\mu}}\Big),
\end{equation}
which bounds its Schmidt rank by
$\ell+1$; the $p$ qubits left of the line bound it by $2^{p}$.

Imposing the condition at the boundaries of consecutive blocks of terms defines the
block class of Fig.~\ref{fig:blocks}: each term anticommutes with all terms of all
earlier blocks or with none of them, and the graph inside a block is arbitrary. The
pilot state then has bond dimension $\ell+1$ at the block boundaries and local
dimension $2^{\mathcal M}$, with $\mathcal M$ the size of the largest block.

In the predecessor-uniform class, every row is all $Z$ or empty left of its diagonal,
so its segment left of any line is also all $Z$ or empty, and the condition holds at
every line. In the small-component class, the condition holds at the boundaries
between components, where every row below is empty left of the line. The block class
therefore contains both the predecessor-uniform class and the small-component class.

\section{Conclusions} \label{sec:conclusions}
On the register that holds its pilot state, a Pauli Hamiltonian $H$ acts as the $m$-term Pauli operator $\hat H$, $HV=V\hat H$, and the pilot state is $\mathcal{P}_{\ell}(\hat H)\ket{\vec 0}$. Under conditions on the code distance $d$, normalizations, expectation values and overlaps of the output of HDQI are therefore inner products on $m$ qubits. When the pilot state has a classical description, the partition function follows from its norm under $d>2\ell$, the condition under which HDQI prepares its state. A Pauli expectation value of a known product of $\kappa$ terms follows under $d>2\ell+\kappa$; for fixed
$\kappa$ and large $d$ a classical computation is comparable to a quantum computation, see Fig.~\ref{fig:frontier}.

We have provided a classical algorithm that samples bit strings $x$ one bit at a time, each with probability $p(x)=\bra{x}\rho_{\mathcal{P}_{\ell}}\ket{x}$. Its cost is polynomial when polynomially many ordered products of Hamiltonian terms are diagonal. We give an example to such a Hamiltonian in App.~\ref{app:FA}.

Finally, we defined a new class of Hamiltonians with an MPS pilot state: Hamiltonians with terms that can be grouped into consecutive blocks such that each term anticommutes with all terms of the earlier blocks or with none of them, while inside a block the anticommutation is arbitrary. Such Hamiltonians have pilot states that are MPS of bond dimension $\ell+1$, and they include the Hamiltonians with predecessor-uniform orderings, blocks of one term; and those with small connected components, blocks without anticommutation between them. For blocks of $O(\log m)$ terms the class enlarges the set of Hamiltonians that satisfy HDQI's Assumption~\ref{as:1}.

Because the classical algorithm then has access to the same pilot state, HDQI applies beyond the reach of our classical algorithm in three respects:

\emph{Access.} Pilot states preparable by a polynomial circuit,
Assumption~\ref{as:1}, that admit no classical description supporting the four operations of Sec.~\ref{sec:hyp-access}, even approximately. No Hamiltonian is known today that admits a preparable and not approximable pilot state. For $d=\infty$, approximating the norm of the thermal pilot state is NP-hard at $\beta=\Theta(\Delta^{-1/2})$ \cite{hastings2026complexity}, with $\Delta$ the degree of the anticommutation graph.

\emph{Code distance.} Hamiltonians with $2\ell<d\le2\ell+\kappa$, for an observable that is a linear combination of known products of $\kappa$ Hamiltonian terms, satisfy the conditions of HDQI and fall outside our classical algorithm. When no decomposition into terms is known, the code distances $2\ell<d\le4\ell$ lie outside the reach of our classical algorithm with an ordinary decoder. A list decoder (App.~\ref{app:list-decoder}) reaches them at a cost that grows with the number of labels it returns; we leave the quantification of this cost, and the identification of Hamiltonians for which it is polynomial, to future work. A similar statement holds for bit-string sampling with the distances $2\ell<d\le2\ell+w_X$. On Gibbs states, an observable that is a known product of $\kappa$ Hamiltonian terms costs a fixed surplus $\kappa$ in code distance, so at large $d$ the classical algorithm reaches the inverse temperature $\beta\approx d/(2.24K)$ that HDQI reaches. Without a known decomposition it needs $d>4\ell$ with an ordinary decoder and reaches half of that inverse temperature [Fig.~\ref{fig:frontier}(c)]. These ranges assume the symmetric split of the Gibbs weight. For thermal states, an asymmetric split (Sec.~\ref{sec:res-thermo}) enables a code distance lower by a term logarithmic in the accuracy, and multiplies the error of approximate access by a factor that can grow exponentially with $n$ at fixed $\beta>0$.

\emph{Output.} Our classical algorithm cannot generate eigenstates of a non-commuting Hamiltonian, since they have no efficient classical description in general. It cannot reach observables with $2^{\Omega(n)}$ Pauli terms, since it evaluates one Pauli term at a time. It cannot sample bit strings outside the conditions of Sec.~\ref{sec:res-records} or compute, at finite $d$, correlators at long times. We make no hardness claim in either direction.

\section*{Data availability}
The code and data that reproduce Figs.~\ref{fig:frontier} and~\ref{fig:FA}, together with an agent-readable version of this paper following the Agentic Publication Protocol~\cite{lu2026agentic}, are available in Ref.~\cite{carmel2026repo}.

\begin{acknowledgments}
Claude Opus~5 and Claude Opus~5.5 (Anthropic) were used to assist in
developing the mathematical formulations, in writing code, and in revising the manuscript for clarity. The authors independently verified every result and take full
responsibility for the content of this paper. NL acknowledges support from ISF-MAFAT Quantum Science and Technology Grant no. 2478/24.
\end{acknowledgments}
\textit{Note added.} While this manuscript was in preparation, three works arrived
independently at the same duality of Eq.~\eqref{eq:gen-lift} \cite{shang2026homomorphic,hastings2026complexity,ShangWangStilckFranca2026}.

\appendix
\makeatletter
\@ifundefined{proposition}{\newtheorem{proposition}{Proposition}}{}
\makeatother

\begin{figure*}[t]
\includegraphics[width=\textwidth]{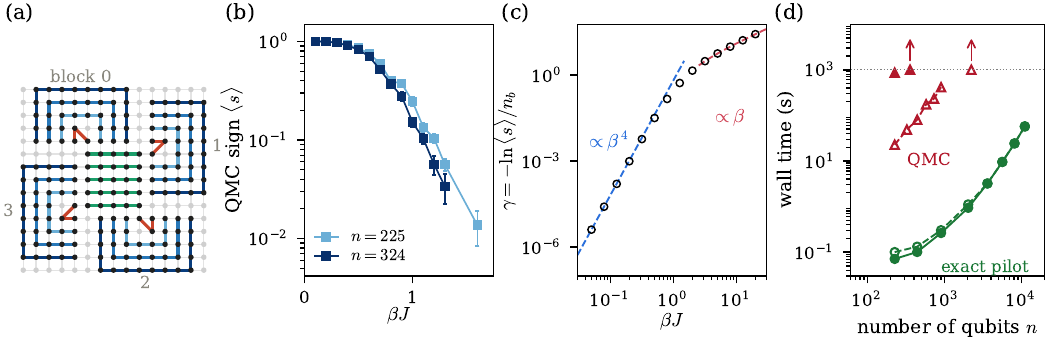}
\caption{(a) The $F(A=3)$ lattice: $n=N^2=225$ qubits on an $N\times N$ grid with $N=15$. Black dots are the qubits on which $H$ acts; gray dots are idle qubits. Blue paths are the arches of blocks 0 to 3, red segments are the bridges, and green segments are the bars.
(b) Measured average sign $\langle s\rangle$ of world-line QMC against $\beta J$ for $n=225$ and $324$, with one-standard-error bars. Each curve ends at the largest $\beta J$ at which, within its time cap, the measured sign exceeds twice its error bar.
(c) Sign rate per bar, $\gamma=-\ln\langle s\rangle/n_b$, from exact diagonalization of one bar with $J'=0.7J$ (circles); it grows as $\gamma\propto \beta^4$ at small $\beta$ and as $\gamma\propto \beta$ at large $\beta$ (dashed). (d) Measured wall time for setup plus $10^3$ samples on one core, at $\beta J=1$ (filled) and $\beta J=0.3$ (open), with arrows marking runs stopped at the time cap (dotted line). The exact pilot state samples $p(x)$ exactly, and QMC runs until $N_{\rm cfg}\langle s\rangle^2\ge10^3$.}\label{fig:FA}
\end{figure*}

\section{Bit-string sampling of a local family in every computational frame}
\label{app:FA}

In this appendix we construct a local Hamiltonian $H$ on $n$ qubits and hide it under a local Clifford unitary $U$ that
sends every computational basis state to a computational basis state times a phase. We then show that the sampler of Sec.~\ref{sec:res-records}, given only the
Pauli strings and couplings of $UHU^\dagger$, draws bit strings from the Gibbs distribution at a cost polynomial in $n$ and independent of $\beta$. In the same frames, the sign of
world-line quantum Monte Carlo (QMC) decays exponentially in $n$, at a rate that grows with $\beta$. Given $U$, each piece of $H$ can be sampled alone; we consider samplers given only the Pauli list which are unaware of the structure of $H$.

The Hamiltonian we construct is shown in Fig.~\ref{fig:FA} (a) and is made of three types of interaction, which we call a \textit{bridge} $H_{br}$ (red lines in the figure), an \textit{arch} $H_{arch}$ (blue lines in the figure), and a \textit{bar} $H_{\rm bar}$ (green lines in the figure). The \textit{bars} alone cause a sign problem for QMC samplers, while the \textit{arches} and \textit{bridges} make the problem harder for other samplers, although we make no complexity-hardness claims for other samplers. We consider a square grid of sites with side length $3(A+2)$, with $n=9(A+2)^2$ qubits in total. The grid is divided into four blocks of arches and bridges and one inner block of bars; see Fig.~\ref{fig:FA}(a). The bridge term, acting on sites $g$, $b$ and $b'$, is defined as
\begin{equation}
  H_{\mathrm{br}}=-J_b\,(X_gZ_b+X_gZ_{b'}),
  \label{eq:FA-bridge}
\end{equation}
with some real coefficient $J_b$. The arch term $H_{arch,j}$ acts on the list of sites connected by a blue line, $v_0,\dots,v_L$, where $L=4j+7$ and $j=0$ for the innermost arch, and takes the form
\begin{align}
  H_{\mathrm{arch},j}=&-J_{j,0}X_{v_0}X_{v_1}-J_{j,1}Z_{v_0}Z_{v_1}X_{v_2}\nonumber\\
  &-\sum_{i=2}^{L-2}J_{j,i}X_{v_{i-1}}Z_{v_i}X_{v_{i+1}}\nonumber\\
  &-J_{j,L-1}X_{v_{L-2}}Z_{v_{L-1}}Z_{v_L}-J_{j,L}X_{v_{L-1}}X_{v_L},
  \label{eq:FA-arch}
\end{align}
with couplings $J_{j,i}>0$. Blocks 1, 2 and 3 are the images of block 0 under rotations of the grid by $90^\circ$, $180^\circ$ and $270^\circ$. The central $h\times h$ square holds $n_b=h\lfloor h/5\rfloor$ bars, each a row of five sites $a,p,t,q,r$, with
\begin{equation}
  H_{\mathrm{bar}}=J\,(X_a+Z_aX_p+Z_aZ_pX_t)+J'\,(Z_aX_q+Z_aX_r),
  \label{eq:FA-bar}
\end{equation}
and $J,J'>0$. Overall, there are $m=4(2A^2+6A+2)+5n_b$ terms in the Hamiltonian, with $n_b=\Theta(n)$.

The frame change $U$ maps each Pauli string to a Pauli string up to a sign, $UP_iU^\dagger=\pm P'_i$, so
$UHU^\dagger$ has the same number of terms as $H$. Conjugation preserves products and commutation relations, so
$UHU^\dagger$ has the same anticommutation graph as $H$. Since $U$ maps basis states to basis states, it maps diagonal
operators to diagonal operators, so a product of terms of $UHU^\dagger$ is diagonal, or proportional to $I$, exactly
when the corresponding product of terms of $H$ is. Hence $UHU^\dagger$ and $H$ have the same space $\mathcal C_X$, the
same number of its elements $N$, and the same distance $d$, and the sampler of Sec.~\ref{sec:res-records} runs on
$UHU^\dagger$ at the same cost as on $H$.

Every arch and bridge term commutes with all other terms, while within a bar $X_a$ anticommutes with the other four terms and $Z_aX_p$ with $Z_aZ_pX_t$, so the anticommutation graph of $H$ splits into isolated vertices and one five-vertex component per bar. Only the bridges give products of terms with no $X$ part, $X_gZ_b\,X_gZ_{b'}=Z_bZ_{b'}$, one for each of the four blocks. Each bridge contributes either none or both of its terms, so $N=2^4=16$ and $w_X=8$. Since none of these products is proportional to $I$, the code distance is $d=\infty$. Since $d=\infty$, no code condition caps $\beta$; any $\beta$ can be reached with a system of any size $n$.

World-line QMC in the computational basis samples configurations of
$Z_\beta=\mathrm{Tr}\,e^{-\beta H}$ with weights $|w|$ and reweights them by the sign of $w$, so its cost grows as
$\langle s\rangle^{-2}$, where $\langle s\rangle=Z_\beta/Z_{\rm abs}$ and $Z_{\rm abs}$ is the same partition function with the signs of all weights removed. A frame change $U$ permutes the matrix elements and multiplies them by phases, so $\langle s\rangle$ is the same for $UHU^\dagger$ as for $H$. Because the arch and bridge terms commute with all other terms, they contribute the same factor to $Z_\beta$ and $Z_{\rm abs}$, and only the bars reduce the sign, giving $\langle s\rangle=e^{-n_b\gamma(\beta)}$ with
\begin{equation}
  \gamma(\beta)=-\ln\frac{\mathrm{Tr}\,e^{-\beta H_{\rm bar}}}{\prod_{i=1}^{5}2\cosh(\beta|c_i|)},
  \label{eq:FA-sign}
\end{equation}
where the product runs over the five couplings of a bar. We compute $\gamma$ by exact diagonalization of the
five-qubit bar, see Fig.~\ref{fig:FA} (c); fits give $\gamma\propto\beta^{4}$ at small $\beta$ and
$\gamma\propto\beta$ at large $\beta$, for $J'=0.7J$. QMC therefore needs $e^{2n_b\gamma(\beta)}$ configurations, with $n_b=\Theta(n)$. This is exponential in $n$ at every $\beta>0$.

To summarize, we construct a local Hamiltonian family $F(A)$ on $n=9(A+2)^2$ qubits, built from commuting arch and bridge terms and from bars of five anticommuting terms, and hide it under a Clifford frame change $U$ that preserves the anticommutation graph, the label space $\mathcal C_X$ with $N=16$, and the code distance $d=\infty$. Because the bars are anticommutation components of five terms and $d=\infty$, our sampler prepares the exact pilot state $e^{-\beta\hat H/2}\ket{\vec0}$ and draws bit strings from the Gibbs distribution of $UHU^\dagger$ at a cost polynomial in $n$ and independent of $\beta$. In the same frames the QMC sign decays as $\langle s\rangle=e^{-n_b\gamma(\beta)}$, with $n_b=\Theta(n)$, so QMC needs a number of configurations exponential in $n$.

\section{A list decoder for Pauli strings of unknown decomposition}
\label{app:list-decoder}

For a Pauli string of unknown decomposition, Secs.~\ref{sec:hyp-code} and~\ref{sec:res-thermo} require $d>4\ell$, which makes the decomposition unique. The condition simplifies the classical algorithm and allows it to use an ordinary decoder. In this appendix we suggest computing expectation values using a list decoder \cite{elias1957list,guruswami2005list}, which makes the classical route applicable to more Hamiltonians.

In the expansion of Sec.~\ref{sec:hyp-code}, a pair $(\vec y_{1},\vec y_{2})$
contributes only if $P_{\vec y_{1}}\propto QP_{\vec y_{2}}R$, that is, only if the
label $\vec e=\vec y_{1}+\vec y_{2}$ satisfies $P_{\vec e}\propto QR$. We call such a
label an explanation of $QR$. It has weight at most $2\ell$, since
$|\vec y_{1}|,|\vec y_{2}|\le\ell$, and we collect the explanations in
\begin{equation}
  E:=\big\{\vec e\in\mathbb F_{2}^{m}:\ |\vec e|\le2\ell,\ QR=\zeta_{\vec e}P_{\vec e},\ |\zeta_{\vec e}|=1\big\}.
  \label{eq:list-E}
\end{equation}
Each contributing pair has exactly one label in $E$, its own sum
$\vec y_{1}+\vec y_{2}$. Inside the group of $\vec e$ every pair has
$\vec y_{1}=\vec y_{2}+\vec e$, and Eq.~\eqref{eq:res-QPR} with
$\vec\delta_{0}=\vec e$ gives its matrix element. Summing the
groups gives, for every $H$,
\begin{equation}
  \frac{\mathrm{Tr}\big[\mathcal{P}_{\ell}(H)^{\dagger}\,Q\,\mathcal{P}_{\ell}(H)\,R\big]}{2^{n}\mathcal N^{2}}
  =\sum_{\vec e\in E}\zeta_{\vec e}\,\bra{\omega}X^{\vec e}Z^{S_{\vec e}}\ket{\omega},
  \label{eq:list-sum}
\end{equation}
where $S_{\vec e}$ is the support of $\vec r+\vec t(\vec e)$, as in
Eq.~\eqref{eq:res-QPR}.

Two different labels $\vec e_{1},\vec e_{2}\in E$ give
$P_{\vec e_{1}+\vec e_{2}}\propto I$, a product of at most $4\ell$ distinct terms
proportional to the identity. Under $\hyperref[hyp:C]{\mathrm C(2\ell,2\ell)}$ the
set $E$ therefore has at most one label, Eq.~\eqref{eq:list-sum} reduces to
Eq.~\eqref{eq:res-pullback}, and Condition~\ref{hyp:Dec} returns that label. For
$d\le4\ell$ we replace Condition~\ref{hyp:Dec} by a list decoder \cite{elias1957list,guruswami2005list}, a classical
algorithm that returns every label of $E$ in time polynomial in $n$.
Equation~\eqref{eq:list-sum} then takes one call to (O2) per label and moves by at
most $2\eta|E|$ under Condition~\ref{hyp:H1Ceta}, so it is efficient when $|E|$ is
polynomial in $m$. The normalization $2^{n}\mathcal N^{2}$ can be computed similarly with $Q=R=I$.

HDQI evaluates the same sum without listing $E$. Since
$(I\otimes R^{\mathsf T})\ket{\Phi^{n}}=(R\otimes I)\ket{\Phi^{n}}$, measuring
$Q\otimes R^{\mathsf T}$ on its output $\ket{\Psi}$ returns the left-hand side of
Eq.~\eqref{eq:list-sum}, and the pairs of all labels in $E$ add in that single measurement, so it does not need such a decoder.

\section{Overlap of the pilot states of an unequal split}
\label{app:split}
Under approximate access the error of Eq.~\eqref{eq:res-split} is divided by the overlap $\langle\omega_L\vert\omega_R\rangle$ of the normalized pilot states $\mathcal N_{L,R}\ket{\omega_{L,R}}:=p_{L,R}(\hat H)\ket{\vec 0}$. We bound its inverse under $\mathrm C(\ell_L,\ell_R)$, the condition of Eq.~\eqref{eq:res-split} itself. By Eqs.~\eqref{eq:gen-pilot} and~\eqref{eq:hyp-iso}, $p_{L,R}(H)=\mathcal N_{L,R}V\ket{\omega_{L,R}}$ and
\begin{equation}
  \langle\omega_L\vert\omega_R\rangle=\frac{2^{-n}\mathrm{Tr}[p_L(H)p_R(H)]}{\mathcal N_L\mathcal N_R} .
\end{equation}
With the amplitudes $\omega_{\vec y}=\bra{\vec y}p(\hat H)\ket{\vec 0}$ and $\mathcal N^{2}=\sum_{\vec y}|\omega_{\vec y}|^{2}$, Eq.~\eqref{eq:hdqi-expansion} gives $p(H)=\sum_{\vec y}\omega_{\vec y}P_{\vec y}$ for every $H$, so
\begin{equation}
  2^{-n}\mathrm{Tr}\,p(H)^{2}=\sum_{\vec y_1,\vec y_2}\omega^{*}_{\vec y_1}\omega_{\vec y_2}\big(P_{\vec y_1},P_{\vec y_2}\big).
\end{equation}
A pair contributes only if $P_{\vec y_1}\propto P_{\vec y_2}$, that is, if $\vec y_1+\vec y_2$ labels a product of at most $2\ell$ terms proportional to the identity. Let $N_{2\ell}$ count these products, the empty one included. Each $\vec y_1$ then pairs with at most $N_{2\ell}$ labels, each pair contributes at most $(|\omega_{\vec y_1}|^{2}+|\omega_{\vec y_2}|^{2})/2$, and $2^{-n}\mathrm{Tr}\,p(H)^{2}\le N_{2\ell}\,\mathcal N^{2}$. Together,
\begin{align}
  \frac{1}{\langle\omega_L\vert\omega_R\rangle}
  &\ge\frac{\sqrt{\mathrm{Tr}\,p_L^{2}\,\mathrm{Tr}\,p_R^{2}}}{\sqrt{N_{2\ell_L}N_{2\ell_R}}\;\mathrm{Tr}[p_Lp_R]}\nonumber\\
  &\approx\frac{1}{\sqrt{N_{2\ell_L}N_{2\ell_R}}}\,\frac{\sqrt{Z_{2\beta_L}Z_{2\beta_R}}}{Z_\beta},
  \label{eq:split-bound}
\end{align}
where the last step replaces each polynomial by the exponential it approximates.

The ratio of partition functions grows exponentially with $n$. Write $\beta_{L,R}=\beta/2\mp\Delta$ with $0\le\Delta\le\beta/2$, so that $2\beta_{L,R}=\beta\mp2\Delta$. The derivatives of $\ln Z_t$ are $\tfrac{d}{dt}\ln Z_t=-\langle H\rangle_t$ and $\tfrac{d^2}{dt^2}\ln Z_t=\mathrm{Var}_t(H)$, the energy variance in the Gibbs state at inverse temperature $t$. Hence $\tfrac{d}{du}\big[\ln Z_{\beta-u}+\ln Z_{\beta+u}\big]=\langle H\rangle_{\beta-u}-\langle H\rangle_{\beta+u}=\int_{-u}^{u}\mathrm{Var}_{\beta+v}(H)\,dv$, which vanishes at $u=0$ together with $\ln Z_{\beta-u}+\ln Z_{\beta+u}-2\ln Z_\beta$. Integrating from $u=0$ to $u=2\Delta$,
\begin{align}
  \ln\frac{\sqrt{Z_{2\beta_L}Z_{2\beta_R}}}{Z_\beta}
  &=\tfrac12\big[\ln Z_{\beta-2\Delta}+\ln Z_{\beta+2\Delta}-2\ln Z_\beta\big]\nonumber\\
  &=\tfrac12\int_{0}^{2\Delta}\!du\int_{-u}^{u}\!dv\,\mathrm{Var}_{\beta+v}(H)
  \;\ge\;2\Delta^{2}v_{\min},
  \label{eq:split-var}
\end{align}
with $v_{\min}$ the least variance on $[\beta-2\Delta,\beta+2\Delta]$, since the region of integration has area $4\Delta^{2}$. For a local Hamiltonian the thermal energy variance is extensive, so $v_{\min}\propto n$ and the ratio is exponential in $n$ for every unequal split. At $\beta_L=0$, $Z_0=2^n$ and $Z_{2\beta}/Z_\beta^2=\mathrm{Tr}\,\rho_\beta^2=e^{-S_2}$, so its logarithm is $(n\ln2-S_2)/2$. At infinite temperature only $\Delta=0$ exists and the ratio is one.
For a local Hamiltonian the prefactor in Eq.~\eqref{eq:split-bound} does not compete with this growth. A product of terms proportional to the identity is either local, of weight $O(1)$, or wraps around the system. Local relations make the code distance $d$ independent of $n$, so the condition $\ell_L+\ell_R<d$ bounds both degrees by a constant. The $m$ terms then form at most $(m+1)^{2\ell}$ products of at most $2\ell$ terms, so $N_{2\ell}$ is polynomial in $n$. Relations that wrap around the system, such as $\prod_{i}Z_iZ_{i+1}=I$ on a ring, are few, and $N_{2\ell}$ stays of order one. In both cases $1/\langle\omega_L\vert\omega_R\rangle$ grows exponentially with $n$ for every $\Delta>0$.

In the cases we examined, $N_{2\ell}$ grows far more slowly than the ratio of partition functions in Eq.~\eqref{eq:split-bound}. We leave the identification of Hamiltonians for which $N_{2\ell}$ grows much faster than this ratio for future work.

\FloatBarrier

\bibliography{bibliography}

\clearpage

\end{document}